\documentclass[11pt]{amsart}
\usepackage[T1]{fontenc}
\usepackage[utf8]{inputenc}
\usepackage{lmodern,amsmath,amssymb,amsthm,mathtools,xcolor}
\usepackage{enumitem,tabularx}
\usepackage[margin=1in]{geometry}
\usepackage{microtype}
\usepackage[hidelinks]{hyperref}
\usepackage{cite}
\hypersetup{pdftitle={The weight hierarchy of projective Reed--Muller codes},pdfauthor={Rodrigo San-José}}
\newtheorem{theorem}{Theorem}[section]
\newtheorem{lemma}[theorem]{Lemma}
\newtheorem{proposition}[theorem]{Proposition}
\newtheorem{corollary}[theorem]{Corollary}
\theoremstyle{definition}

\newtheorem{remark}[theorem]{Remark}
\newtheorem{example}[theorem]{Example}
\newcommand{\F}{\mathbb F}
\newcommand{\N}{\mathbb N}
\newcommand{\PP}{\mathbb P}
\newcommand{\Aff}{\mathbb A}
\newcommand{\ev}{\operatorname{ev}}
\DeclareMathOperator{\wdeg}{wdeg}
\newcommand{\PRM}{\operatorname{PRM}}
\newcommand{\RM}{\operatorname{RM}}
\newcommand{\Span}{\operatorname{Span}}
\newcommand{\supp}{\operatorname{supp}}
\newcommand{\card}[1]{\left|#1\right|}
\numberwithin{equation}{section}

\title[The weight hierarchy of projective Reed--Muller codes]{The weight hierarchy of projective Reed--Muller codes}
\author{Rodrigo San-Jos\'e}
\address{Department of Mathematics, Virginia Tech, Blacksburg, VA, USA}
\email{rsanjose@vt.edu}
\date{}
\thanks{The author was partially supported by the Commonwealth Cyber Initiative, an AMS-Simons Travel Grant, and by Grant PID2022-138906NB-C21 funded by MICIU/AEI/10.13039/501100011033 and by ERDF/EU}
\begin{document}

\begin{abstract}
We determine the complete weight hierarchy of projective Reed--Muller codes, proving the formula conjectured by the author in earlier work. We map the rational points of projective space to a monomial curve and use its numerical semigroup to compute the minimum Hilbert function among sets with a prescribed number of points. We prove that the resulting semigroup form of the Andersen--Geil bound (Feng--Rao bound for primary codes) is sharp for every generalized Hamming weight.
\end{abstract}

\maketitle

\section{Introduction}\label{sec:intro}
Let \(\F_q\) be a finite field. We study the maximum number of common
zeros in \(\PP^m(\F_q)\) of \(r\) homogeneous polynomials of degree \(d\)
whose evaluations are linearly independent.
For \(Z\subseteq\PP^m(\F_q)\), the equations
\(F(P)=0\), \(P\in Z\), are linear in the coefficients of a form \(F\)
of degree \(d\). Their rank is \(H_Z(d)\), the Hilbert function of \(Z\)
in degree \(d\). We determine the minimum of \(H_Z(d)\) over all sets
of a given cardinality, for every \(d\ge1\).
This solves in full generality a problem that dates back to the work of
Tsfasman and Boguslavsky~\cite{Boguslavsky1997} and has been open for more
than 25 years; the case \(d<q\) was solved only recently~\cite{SJ}.

This problem has an equivalent formulation in coding theory.
Evaluating homogeneous polynomials of degree \(d\) at the rational points
of \(\PP^m\) over \(\F_q\) gives the projective Reed--Muller code
\(\PRM_q(d,m)\), introduced by Lachaud~\cite{Lachaud}, whose main
parameters were determined by S{\o}rensen~\cite{Sorensen}.
For a linear code \(C\) and \(1\le r\le\dim C\), the \(r\)-th generalized
Hamming weight \(d_r(C)\) is the least support size of an \(r\)-dimensional
subcode of \(C\); in particular, \(d_1(C)\) is the minimum distance of \(C\).
Wei~\cite{Wei} gave a systematic treatment of these weights, which have
been determined for several families of evaluation
codes~\cite{HP,beelenGHWcartesian,sanjoseGHWNT,sanjose_complete_intersections,munueraGHWhermitica}.
Each \(r\)-dimensional subcode of \(\PRM_q(d,m)\) is spanned by the
evaluations of \(r\) forms of degree \(d\), and its support is the
complement of their common zeros. Hence the weight hierarchy
of \(\PRM_q(d,m)\), that is, the list of all its generalized Hamming weights,
is determined by the maximum numbers of common zeros described above, or
equivalently by the minimum of \(H_Z(d)\) over sets \(Z\) of each
cardinality (see Remark~\ref{rem:weights-from-restrictions}).

Both formulations have received considerable attention since the early
1990s. For a single form, Serre~\cite{Serre} and S{\o}rensen~\cite{Sorensen}
determined the maximum number of rational points on a projective
hypersurface of degree \(d\le q\). Boguslavsky~\cite{Boguslavsky1997}
solved the case of two forms for \(d<q-1\), and a proposed formula for
every \(r\) and \(d<q-1\) became known as the Tsfasman--Boguslavsky
conjecture. Datta and Ghorpade proved it for \(1\le r\le m+1\)~\cite{DG}
and gave counterexamples for larger \(r\)~\cite{DGRemarks2017}.
Beelen, Datta, and Ghorpade obtained further exact values~\cite{BDG18}.
In~\cite{BDG22} they used their projective footprint bound~\cite{BDG19footprint}
to obtain upper bounds on the number of common rational zeros and conjectured
a formula for the maximum when \(1\le d<q\) and \(1\le r\le\dim\PRM_q(d,m)\).
Singhal and Lin~\cite{SL} proved this conjecture when \(q\) is sufficiently
large in terms of \(m\), \(d\), and \(r\). Lin and
Singhal~\cite[Thm.~1.5]{LinSinghal2025} settled the plane case \(m=2\) for
every \(d<q\), through a related problem about zero-dimensional
intersections of hypersurfaces. For this related problem,
Lin proved the conjectured formula for a range of
\(r\)~\cite[Thm.~1.5]{LinArtinian2026} and studied a \(k\)-dimensional
version~\cite{LinDimension2026}.
In~\cite{SJ}, the author proved the conjecture of Beelen, Datta, and
Ghorpade in its full range \(1\le d<q\) and \(1\le r\le\dim\PRM_q(d,m)\)
by combining Green's hyperplane restriction theorem with a footprint
argument that reduces the problem to the affine bound of Heijnen and
Pellikaan \cite{HP}.
For each \(1\le d<q\), the same paper gives a
nested family of subcodes attaining all the generalized Hamming weights.

In~\cite[Sec.~6]{SJ}, two sets \(Z_n^-\) and \(Z_n^+\) with
\(|Z_n^-|=|Z_n^+|=n\) were constructed by successively filling affine
spaces and choosing points at infinity. Their Hilbert functions give an
upper bound for each weight. The author proved sharpness for all weights when \(d<q\)
and, by lifting subcodes, for certain weights in higher degrees
\cite[Thm.~6.7, Lem.~6.10, and Prop.~6.12]{SJ}. Computations with the
Sage package \texttt{GHWs}~\cite{sanjoseGHWsPackage} verified sharpness
in further cases for small \(q\) and \(m\).
In this paper, we prove that the corresponding bound is sharp in every degree and give a second
expression for the weights in terms of a numerical semigroup.

For \(m\ge0\), let \(p_m=1+q+\cdots+q^m\) be the number
of points of \(\PP^m(\F_q)\). For \(m\ge1\), let \(\mathcal S_m\) be the numerical
semigroup generated by \(\omega_i=(q^m-q^{m-i})/(q-1)\) for
\(1\le i\le m\). Since \(p_m=q\omega_1+\omega_m\) belongs to
\(\mathcal S_m\), we may take its Ap\'ery set \(E_m\) with respect to
\(p_m\). We write
\[
 E_m=\{e\in\mathcal S_m:e-p_m\notin\mathcal S_m\},\qquad
 E_{m,d}=\{e\in E_m:(q-1)e<dq^m\}.
\]

The main results of this paper are summarized in the following theorem.

\begin{theorem}\label{thm:main}
Let \(m,d\ge1\). For every \(1\le r\le\dim\PRM_q(d,m)\),
\begin{equation}\label{eq:sharpweights}
 d_r(\PRM_q(d,m))
    =\min_{\substack{B\subseteq E_{m,d}\\ \card B=r}}
      \card{E_m\cap\bigcup_{e\in B}(e+\mathcal S_m)}.
\end{equation}
For every \(0\le n\le p_m\),
\begin{equation}\label{eq:mainHilbert}
 \min_{\substack{Z\subseteq\PP^m(\F_q)\\ \card Z=n}} H_Z(d)
   =\min\{H_{Z_n^-}(d),H_{Z_n^+}(d)\}.
\end{equation}
\end{theorem}

The equality in~\eqref{eq:mainHilbert} proves~\cite[Conj.~6.9]{SJ}.
This minimum is computed recursively by~\eqref{eq:canonical}, and
\(p_m-n\) is a generalized Hamming weight precisely when the minimum
increases from \(n\) to \(n+1\) (Corollary~\ref{cor:weights}).
Corollary~\ref{cor:lift} answers the question in~\cite[Rem.~6.11]{SJ}.

The proof goes as follows. Let \(K=\F_{q^{m+1}}\). We first identify \(\PP^m(\F_q)\) with the
\(K\)-rational points on a monomial curve for which the parameter \(U\)
is a \(p_m\)-th root of unity. We evaluate the monomials \(U^e\), \(e\in E_m\),
at these roots in increasing order of exponent. The evaluations with
\(e\in E_{m,d}\) form a basis of \(\PRM_q(d,m)\) after extending scalars
to \(K\) and rescaling the evaluation coordinates. For this ordering,
the semigroup form of the Andersen--Geil bound~\cite{AG} (also called
the Feng--Rao bound for primary codes) gives the minimum
in~\eqref{eq:sharpweights} as a lower bound for the \(r\)-th weight.
The main difference from the affine case is that a projective exponent
vector may have an entry equal to \(q\). A shifting argument lets us assume an exchange property between the last
coordinate and the earlier ones (Proposition~\ref{prop:shifting}).
Vectors with an entry \(q\) before the last coordinate correspond to
exponents in dimension \(m-2\) and degree \(d-q+1\). For the remaining
vectors, a compression argument in the style of Clements and
Lindstr{\"o}m~\cite{CL}, together with the exchange property, reduces
the count to the affine bound of Heijnen and Pellikaan~\cite{HP}
(Lemma~\ref{lem:twoestimates}).
Combining these estimates with projective duality, we prove by induction
on \(m\) that the minimum of \(H_Z(d)\) over all \(Z\) with \(|Z|=n\)
equals the minimum of \(\card{G\cap E_{m,d}}\) over all
\(G\subseteq E_m\) with \(|G|=n\) that are decreasing in the semigroup
order. Passing to complements in \(E_m\) then gives equality
in~\eqref{eq:sharpweights}.
The induction on \(m\) also gives a recursion for the minimum of
\(H_Z(d)\) in terms of the number of points placed at infinity.
We determine which choices for this number suffice to attain the minimum.
Comparing these choices with the recursive constructions of \(Z_n^-\)
and \(Z_n^+\), we show by induction on \(n\) that one of the two sets
attains the minimum, proving~\eqref{eq:mainHilbert}.

The paper is organized as follows. In Section~\ref{sec:prelim} we
recall the affine bound and duality for projective Reed--Muller codes.
In Section~\ref{sec:numerical-footprint} we study monomial evaluations
on the curve, and in Section~\ref{sec:decreasingsets} we derive bounds for
decreasing sets of exponent vectors by comparing them with sets in smaller
dimensions. In
Section~\ref{sec:dimensioninduction} we use induction on \(m\) to
determine the minimum Hilbert function and prove~\eqref{eq:sharpweights}.
Corollary~\ref{cor:affine-weight-recursion} expresses each weight in
terms of affine weights and projective weights in smaller dimensions.
Finally, in Section~\ref{sec:identification} we show that \(Z_n^-\)
or \(Z_n^+\) attains the minimum. For ease of reading, we include Table~\ref{tab:main-notation} listing the main notation that we use. 

\begin{table}[!ht]
\caption{Main notation}\label{tab:main-notation}
\renewcommand{\arraystretch}{1.12}
\begin{tabularx}{\textwidth}{@{}l@{\quad}X@{\quad}l@{}}
Notation & Meaning & Section\\
\hline
$p_m$ & $1+q+\cdots+q^m$, the number of points of $\PP^m(\F_q)$.
  & \ref{sec:intro}\\
$A(t,d)$ & Number of integers $0\le i<t$ whose base-$q$ digit sum is at most $d$.
  & \ref{ss:affinecase}\\
$\mathcal L_j(t)$ & First $t$ points of $\Aff^j(\F_q)$ in the chosen lexicographic order.
  & \ref{ss:affinecase}\\
$C_d^{(\epsilon)}(m)$ & For $d\ge1$, the degree-$d$ projective Reed--Muller code,
  with the constant word adjoined if $\epsilon=1$ (allowed when $q-1\mid d$).
  For $d\le0$, the code is zero except for
  $C_0^{(1)}(m)=\Span_{\F_q}\{\mathbf1\}$.
  & \ref{ss:duality}\\
$k_d^{(\epsilon)}(m)$ & Dimension of $C_d^{(\epsilon)}(m)$. For $d\ge1$, $k_d(m)=k_d^{(0)}(m)$.
  & \ref{ss:duality}\\
$H_Z^{(\epsilon)}(d)$ & Dimension of the restriction of $C_d^{(\epsilon)}(m)$ to $Z$.
  & \ref{ss:duality}\\
$d^\perp,\ \epsilon^\perp$ & $d^\perp=m(q-1)-d$, with
  $\epsilon^\perp=1-\epsilon$ if $q-1\mid d$ and
  $\epsilon^\perp=0$ otherwise.
  & \ref{ss:duality}\\
$\mu_C(n)$ & Minimum of $\dim(C|_Z)$ over all sets $Z$ of coordinates of $C$ with $|Z|=n$.
  & \ref{sec:prelim}\\
$\omega_i$ & $(q^m-q^{m-i})/(q-1)$ for $1\le i\le m$, with $\omega_0=0$.
  & \ref{sec:intro}, \ref{sec:numerical-footprint}\\
$\wdeg_m(u)$ & Weighted degree $\sum_{i=1}^m u_i\omega_i$ of the monomial with exponent vector $u$.
  & \ref{sec:numerical-footprint}\\
$\mathcal S_m,\ \preceq_m$ & Numerical semigroup generated by $\omega_1,\ldots,\omega_m$.
  For $e,f\in\mathcal S_m$, $e\preceq_m f$ means $f-e\in\mathcal S_m$.
  & \ref{sec:numerical-footprint}\\
$E_m$ & Ap\'ery set $\{e\in\mathcal S_m:e-p_m\notin\mathcal S_m\}$.
  & \ref{sec:intro}\\
$E_{m,d}^{(\epsilon)}$ & $\{e\in E_m:(q-1)e<dq^m+\epsilon\}$, with $E_{m,d}=E_{m,d}^{(0)}$.
  & \ref{ss:monomial-basis}\\
$D_m$ & Vectors in $[0,q-1]^m$, together with those obtained by replacing
  one entry by $q$ and setting all later entries to zero. Weighted degree maps $D_m$ bijectively onto $E_m$.
  & \ref{ss:monomial-basis}\\
$\Delta_Z$ & Vectors in $D_m$ whose weights are the exponents of the monomials in the footprint of $Z$ on the monomial curve.
  & \ref{ss:monomial-basis}\\
$N_\Delta^{(\epsilon)}(d)$ & $\card{\wdeg_m(\Delta)\cap E_{m,d}^{(\epsilon)}}$ for $\Delta\subseteq D_m$.
  & \ref{ss:monomial-basis}\\
$h_d^{(\epsilon)}(n)$ & Minimum of $H_Z^{(\epsilon)}(d)$ over all $Z\subseteq\PP^k(\F_q)$
  with $|Z|=n$, where $k$ is least with $n\le p_k$. We write $h_d=h_d^{(0)}$.
  & \ref{ss:minimum-recursion}\\
$Z_n^\pm$ & The two sets in Theorem~\ref{thm:main}, constructed recursively with $|Z_n^\pm|=n$.
  & \ref{ss:two-point-sets}\\
\hline
\end{tabularx}
\end{table}

\section{Affine Hilbert functions and projective duality}
\label{sec:prelim}
Let \(S=\F_q[X_0,\ldots,X_m]\), and denote by \(S_d\) its vector
space of homogeneous polynomials of degree \(d\). For each point of
\(\PP^m(\F_q)\) we choose the representative whose leftmost nonzero
coordinate is one. Evaluating \(S_d\) at these representatives gives
\(\PRM_q(d,m)\), whose dimension we denote by \(k_d(m)\).
For \(Z\subseteq\PP^m(\F_q)\), let \(I(Z)\) be its homogeneous
vanishing ideal. Then \(H_Z(d)=\dim_{\F_q}(S/I(Z))_d\). We use the convention \(p_j=0\) for \(j<0\).
For integers \(a,b\), write \([a,b]=\{i\in\mathbb Z:a\le i\le b\}\)
and \([a,b)=\{i\in\mathbb Z:a\le i<b\}\).

A linear code \(C\) of length \(N\) over \(\F_q\) is a vector subspace
of \(\F_q^N\). For \(1\le r\le\dim C\), its \(r\)-th generalized
Hamming weight is
\[
 d_r(C)=\min\{\card{\supp(D)}:D\subseteq C,\ \dim D=r\},
 \qquad
 \supp(D)=\{i:c_i\ne0\text{ for some }c\in D\}.
\]
The set \(\{d_r(C):1\le r\le\dim C\}\) is called the weight hierarchy of \(C\).
For a linear code \(C\) and a set \(Z\) of coordinates, let
\(C|_Z=\{c|_Z:c\in C\}\) be the code obtained by puncturing \(C\)
on the complementary set \(Z^c\). We write \(\operatorname{Short}_Z(C)\)
for the restrictions to \(Z\) of the words of \(C\) that vanish on \(Z^c\). 

\begin{remark}\label{rem:weights-from-restrictions}
Let \(C\) have length \(N\) and dimension \(k\). For \(0\le n\le N\) we have
\begin{equation}\label{eq:weight-restriction}
 \mu_C(n):=\min_{\card Z=n}\dim(C|_Z)
   =\card{\{r\in[1,k]:d_r(C)>N-n\}}.
\end{equation}
Indeed, \(\dim\operatorname{Short}_{Z^c}(C)=k-\dim(C|_Z)\), so
\(k-\mu_C(n)\) is the largest dimension of a subcode whose words
vanish on a common set of \(n\) coordinates. Since the support of a
subcode is the complement of its common zero coordinates, we obtain
\[
 d_r(C)\le N-n \quad\Longleftrightarrow\quad r\le k-\mu_C(n).
\]
For fixed \(n\in[0,N]\), exactly \(\mu_C(n)\) indices \(r\in[1,k]\) fail
the inequality on the right, which proves~\eqref{eq:weight-restriction}.
For fixed \(r\in[1,k]\), the largest \(n\) satisfying the inequality
on the left is \(N-d_r(C)\), so the same equivalence gives
\begin{equation}\label{eq:max-zeros-weight}
 N-d_r(C)=\max\{n\in[0,N]:\mu_C(n)\le k-r\}.
\end{equation}
For \(C=\PRM_q(d,m)\) with \(d\ge1\), the restriction \(C|_Z\)
consists of the evaluations on \(Z\) of the degree-\(d\) forms.
Hence \(\dim(C|_Z)=H_Z(d)\) and
\[
 \mu_{\PRM_q(d,m)}(n)
 =\min_{\substack{Z\subseteq\PP^m(\F_q)\\ \card Z=n}} H_Z(d).
\]
The shortening formula then gives
\(\dim_{\F_q}\operatorname{Short}_{Z^c}(C)=k_d(m)-H_Z(d)\).
\end{remark}

\subsection{Affine case}\label{ss:affinecase}
Let \(\N\) denote the set of nonnegative integers. For \(j\in\N\) and
\((u_{j-1},\ldots,u_0)\in[0,q-1]^j\), write
\[
 (u_{j-1},\ldots,u_0)_q=\sum_{h=0}^{j-1} u_h q^h.
\]
We write base-\(q\) digits with the most significant digit first and allow leading zeros.
For \(i=(u_{j-1},\ldots,u_0)_q\), let \(\sigma_q(i)=\sum_{h=0}^{j-1} u_h\)
be its digit sum. As in~\cite{SJ}, write
\[
 A(t,d)=\card{\{i\in[0,t):\sigma_q(i)\le d\}},
\]
for \(t\in\N\) and \(d\in\mathbb Z\).
Equivalently, choose \(j\ge1\) with \(t\le q^j\) and list the tuples
in \([0,q-1]^j\) in increasing lexicographic order. Then
\(A(t,d)\) is the number of the first \(t\) tuples whose entries sum
to at most \(d\). Indeed, the integers \((u_{j-1},\ldots,u_0)_q\) increase from \(0\) to
\(q^j-1\) as \((u_{j-1},\ldots,u_0)\) runs through the tuples in this order.

In each coordinate, choose an ordering of \(\F_q\), and list the points
of \(\Aff^j(\F_q)\) in increasing lexicographic order, with the first
coordinate most significant. For \(0\le t\le q^j\), let
\(\mathcal L_j(t)\) denote the set of the first \(t\) points.
For \(Y\subseteq\Aff^j(\F_q)\), let \(H_Y^{\mathrm{aff}}(d)\) be the
dimension of the space of evaluations on \(Y\) of polynomials of total
degree at most \(d\), with value zero for \(d<0\).

A subset \(\Lambda\subseteq\N^j\) is decreasing (sometimes called downward closed) if \(v\in\Lambda\)
and \(0\le u_i\le v_i\) for \(1\le i\le j\) imply \(u\in\Lambda\). Write
\(\lvert u\rvert=u_1+\cdots+u_j\) and
\(\Lambda_{\le d}=\{u\in\Lambda:\lvert u\rvert\le d\}\).

\begin{lemma}\label{lem:affinehilbert}
Let \(j\ge0\), \(Y\subseteq\Aff^j(\F_q)\), and \(0\le t\le q^j\).
For every integer \(d\) we have
\[
 H_Y^{\mathrm{aff}}(d)\ge A(\card Y,d),\qquad
 H_{\mathcal L_j(t)}^{\mathrm{aff}}(d)=A(t,d).
\]
For every decreasing \(\Lambda\subseteq[0,q-1]^j\),
\begin{equation}\label{eq:affinedecreasing}
 \card{\Lambda_{\le d}}\ge A(\card\Lambda,d).
\end{equation}
\end{lemma}

\begin{proof}
To prove the bound for \(H_Y^{\mathrm{aff}}(d)\), suppose first that \(0\le d<j(q-1)\). Let
\(\RM_q(d,j)\) denote the affine Reed--Muller code obtained by
evaluating on all of \(\Aff^j(\F_q)\) in degree at most \(d\).
Its dimension is \(k=A(q^j,d)\), since the
monomials of total degree at most \(d\) with each exponent less than
\(q\) give a basis of the affine code. List the integers \(i<q^j\) in
\(\N\) with \(\sigma_q(i)\le d\) as \(a_1<\cdots<a_k\).
For \(1\le\ell\le k\), write \(a_\ell=(\alpha_{j-1},\ldots,\alpha_0)_q\).
Then \((\alpha_{j-1},\ldots,\alpha_0)\) is the \(\ell\)-th tuple in
increasing lexicographic order among
those whose entries sum to at most \(d\). Replacing each digit
\(\alpha_i\) by \(q-1-\alpha_i\) reverses the order and takes these
tuples onto those whose entries sum to at least \(j(q-1)-d\). Hence
\((q-1-\alpha_{j-1},\ldots,q-1-\alpha_0)\) is the \((k-\ell+1)\)-st tuple
in the latter set. By \cite[Thm.~5.10]{HP},
\[
 d_{k-\ell+1}(\RM_q(d,j))
   =1+(q-1-\alpha_{j-1},\ldots,q-1-\alpha_0)_q
   =q^j-a_\ell.
\]
Thus~\eqref{eq:weight-restriction} gives
\[
 \mu_{\RM_q(d,j)}(t)=\card{\{\ell\in[1,k]:a_\ell<t\}}=A(t,d).
\]
In particular, \(H_Y^{\mathrm{aff}}(d)\ge A(\card{Y},d)\).
For \(d\ge j(q-1)\), every integer \(0\le i<q^j\) has digit sum
at most \(d\), so \(A(\card Y,d)=\card Y\). We also have
\(H_Y^{\mathrm{aff}}(d)=\card Y\), since every reduced monomial
has degree at most \(d\) and hence the evaluation map on \(Y\)
is surjective.

Let \(d\ge0\) and let \(\Lambda\subseteq[0,q-1]^j\) be a
decreasing set. For \(1\le i\le j\), write
\(\gamma_{i,0},\ldots,\gamma_{i,q-1}\) for the chosen ordering of
\(\F_q\) in the \(i\)-th coordinate. Set
\(
 Y_\Lambda
 =\{(\gamma_{1,u_1},\ldots,\gamma_{j,u_j}):
      (u_1,\ldots,u_j)\in\Lambda\}.
\)
The proof of \cite[Lem.~6.5]{SJ} applies to these coordinate
orderings by using the polynomial
\(\prod_{i=1}^j\prod_{h=0}^{u_i-1}(X_i-\gamma_{i,h})\) for the
index \(u\). It gives
\(H_{Y_\Lambda}^{\mathrm{aff}}(d)=\card{\Lambda_{\le d}}\).
Applying the bound for \(H_Y^{\mathrm{aff}}(d)\) to \(Y_\Lambda\)
gives \eqref{eq:affinedecreasing}, since \(\card{Y_\Lambda}=\card\Lambda\).
For \(\mathcal L_j(t)\), the indexing tuples are precisely the digit tuples
\((b_{j-1},\ldots,b_0)\) with \((b_{j-1},\ldots,b_0)_q<t\).
They form a decreasing set because lowering any digit lowers the
associated integer. The same dimension formula therefore gives
\(H_{\mathcal L_j(t)}^{\mathrm{aff}}(d)=A(t,d)\).
\end{proof}

In future sections we shall use the following two consequences of~\eqref{eq:affinedecreasing}.

\begin{lemma}
For all \(v,t\in\N\) and \(d\in\mathbb Z\), we have
\begin{equation}\label{eq:affineinterval}
 A(v+t,d)\le A(v,d)+A(t,d).
\end{equation}
For \(k\ge1\), \(q^{k-1}\le a\le q^k\), \(0\le t\le q^k-q^{k-1}\),
and \(d\in\mathbb Z\), we have
\begin{equation}\label{eq:affineincrement}
 A(a+t,d)-A(a,d)\le A(t,d-1).
\end{equation}
\end{lemma}

\begin{proof}
We first prove~\eqref{eq:affineincrement}. For \(0\le s\le q^k\), let \(C(s)\)
consist of the first \(s\) tuples of \([0,q-1]^k\) in lexicographic order.
Writing these tuples as \((v,u)\), consider
\[
 \Lambda=\{(v,u,0):(v,u)\in C(a)\}
       \cup\{(0,u,v+1):(v,u)\in C(t)\}.
\]
Since \(t\le(q-1)q^{k-1}\), we have \(v\le q-2\) on \(C(t)\).
Both \(C(a)\) and \(C(t)\) are decreasing, and \(a\ge q^{k-1}\)
ensures that \(C(a)\) contains every \((0,u)\) with \(u\in[0,q-1]^{k-1}\). Thus \(\Lambda\)
is a decreasing subset of \([0,q-1]^{k+1}\) of cardinality \(a+t\).
Applying~\eqref{eq:affinedecreasing} and counting by the last
coordinate gives
\[
 A(a+t,d)\le\card{\Lambda_{\le d}}=A(a,d)+A(t,d-1).
\]

To obtain~\eqref{eq:affineinterval}, choose \(j\) with \(q^j>v+t\).
Adding \(q^j\) to an integer in \([v,v+t)\) increases its base-\(q\)
digit sum by one. Hence
\[
 A(v+t,d)-A(v,d)
 =A(q^j+v+t,d+1)-A(q^j+v,d+1)
 \le A(t,d),
\]
where the inequality follows from~\eqref{eq:affineincrement} with
\(k=j+1\) and \(a=q^j+v\).
\end{proof}

\subsection{Duality and restriction to a set of points}\label{ss:duality}
Let \(0<d<m(q-1)\) and write \(d^{\perp}=m(q-1)-d\). By
S{\o}rensen's duality theorem~\cite[Thm.~2]{Sorensen},
\[
 \PRM_q(d,m)^\perp=
 \begin{cases}
  \PRM_q(d^{\perp},m), & q-1\nmid d,\\
  \PRM_q(d^{\perp},m)+\Span_{\F_q}\{\mathbf1\}, & q-1\mid d,
 \end{cases}
\]
where \(\mathbf1=(1,\ldots,1)\). To treat a code and its dual in the
same argument, we use the following notation.
For \(d\ge1\), let \(C_d^{(0)}(m)=\PRM_q(d,m)\) and, if \(q-1\mid d\), let
\[
 C_d^{(1)}(m)=\PRM_q(d,m)+\Span_{\F_q}\{\mathbf1\}.
\]
For \(d<0\) we take \(C_d^{(\epsilon)}(m)=\{0\}\), and at degree zero we set
\[
 C_0^{(0)}(m)=\{0\},\qquad C_0^{(1)}(m)=\Span_{\F_q}\{\mathbf1\}.
\]
Throughout, \(\epsilon\) is either \(0\), or \(1\) with \(q-1\mid d\), which is what we call admissible values for $\epsilon$. 
We write
\[
 k_d^{(\epsilon)}(m)=\dim C_d^{(\epsilon)}(m),\qquad
 H_Z^{(\epsilon)}(d)=\dim\bigl(C_d^{(\epsilon)}(m)|_Z\bigr).
\]
For \(d\ge1\), we have \(k_d^{(0)}(m)=k_d(m)\) and \(H_Z^{(0)}(d)=H_Z(d)\).
Restriction to the empty set has dimension zero. For \(Z\ne\emptyset\),
we have \(H_Z^{(\epsilon)}(d)=0\) for \(d<0\) and
\(H_Z^{(\epsilon)}(0)=\epsilon\), while \(H_Z(0)=1\).
We use these values throughout.

Let \(m\ge1\). At degree \(m(q-1)\) the corresponding code consists of the
vectors whose coordinates sum to zero~\cite{Sorensen}. Since
\(p_m\equiv1\bmod\operatorname{char}(\F_q)\), adjoining \(\mathbf1\)
gives all of \(\F_q^{p_m}\). Thus, for \(n=\card Z\),
\begin{equation}\label{eq:topdegree}
 H_Z^{(0)}(m(q-1))=\min(n,p_m-1),\qquad H_Z^{(1)}(m(q-1))=n.
\end{equation}

For \(d>m(q-1)\) the code is the full space~\cite{Sorensen}.
For any \(m\ge0\) and any integer \(d\), let \(d^{\perp}=m(q-1)-d\) and set
\(\epsilon^\perp=1-\epsilon\) if \(q-1\mid d\), and \(\epsilon^\perp=0\)
otherwise. Then
\begin{equation}\label{eq:codedual}
 \bigl(C_d^{(\epsilon)}(m)\bigr)^\perp=C_{d^{\perp}}^{(\epsilon^\perp)}(m).
\end{equation}
Extending a vector on
\(Z\) by zeros on \(Z^c\) gives
\begin{equation}\label{eq:shortendual}
 \operatorname{Short}_Z(C)=(C^\perp|_Z)^\perp,
\end{equation}
where the last orthogonal complement is taken in \(\F_q^Z\).
Applying this equality to \(C=C_{d^{\perp}}^{(\epsilon^\perp)}(m)\) gives
\begin{equation}\label{eq:restrictiondual}
 H_Z^{(\epsilon)}(d)
  =\dim\bigl(C_d^{(\epsilon)}(m)|_Z\bigr)
  =\card Z-k_{d^{\perp}}^{(\epsilon^\perp)}(m)+H_{Z^c}^{(\epsilon^\perp)}(d^{\perp}).
\end{equation}
Indeed, \(\dim\operatorname{Short}_Z\bigl(C_{d^{\perp}}^{(\epsilon^\perp)}(m)\bigr)
=k_{d^{\perp}}^{(\epsilon^\perp)}(m)-H_{Z^c}^{(\epsilon^\perp)}(d^{\perp})\).

On a projective subspace \(\mathcal V\) of dimension $s$ defined over $\F_q$, take as homogeneous
coordinates the restrictions of \(X_0,\ldots,X_m\) in order, omitting
each one that is a linear combination of the preceding restrictions.
This retains the leftmost nonzero coordinate of every point of \(\mathcal V\),
so the representatives have the same normalization as in \(\PP^m\).
The restriction of \(C_d^{(\epsilon)}(m)\) to \(\mathcal V(\F_q)\)
is then \(C_d^{(\epsilon)}(s)\), since every form on the subspace
extends to the ambient space and the constant word restricts to the
constant word. Consequently, for $Z\subseteq\mathcal V(\F_q)$, we may compute
$H_Z^{(\epsilon)}(d)$ in $\mathcal V$ or in $\PP^m$.
In particular, if \(\mathcal H\) is a rational
hyperplane in \(\PP^m\), \(m\ge1\), then
\begin{equation}\label{eq:hyperplaneshortening}
 \operatorname{Short}_{\mathcal H(\F_q)}\bigl(C_d^{(\epsilon)}(m)\bigr)
   =\bigl(C_{d^{\perp}}^{(\epsilon^\perp)}(m-1)\bigr)^\perp
   = C_{d-q+1}^{(\epsilon)}(m-1).
\end{equation}
The first equality follows from~\eqref{eq:shortendual}, since
\eqref{eq:codedual} and the subspace restriction above identify the
restriction of the dual to \(\mathcal H(\F_q)\) with
\(C_{d^\perp}^{(\epsilon^\perp)}(m-1)\). Applying~\eqref{eq:codedual}
in dimension \(m-1\) gives the second equality, since
\((m-1)(q-1)-d^\perp=d-q+1\).
The degree shifts \(d-1\) on the affine chart and \(d-q+1\) at infinity
also appear in~\cite{SanJose}: the first in the recursive construction of
\(\PRM_q(d,m)\)~\cite[Thm.~4]{SanJose}, and both in the recursive lower
bound for its generalized Hamming weights~\cite[Thm.~7]{SanJose}.

\begin{example}
Let \(d\ge1\) and consider \(\PRM_q(d,m)\). A codeword vanishing on
\(X_0=0\) restricts on \(X_0=1\) to an affine evaluation of degree at
most \(d-1\). A codeword vanishing on the affine chart restricts at
infinity to an evaluation of degree \(d-q+1\) for \(d\ge q\), and to
zero for \(1\le d<q\). For example, \(X_i^q-X_iX_0^{q-1}\) vanishes on
the chart and agrees with \(X_i\) on the rational points at infinity.
\end{example}

\section{Evaluations on a monomial curve}\label{sec:numerical-footprint}

In this section, we consider a change of coordinates as in~\cite{SJ}.
In these coordinates, the rational points of \(\PP^m\) are parametrized
by the \(p_m\)-th roots of unity. This information will be later used to derive the semigroup version of the Andersen--Geil bound \cite{AG}.

Let \(m\ge1\), let \(K=\F_{q^{m+1}}\), and choose an \(\F_q\)-basis
\(a_0,\ldots,a_m\) of \(K\). For \(0\le i\le m\), let
\[
 L_i=\sum_{j=0}^m a_j^{q^{m-i}}X_j .
\]
These forms are linearly independent over \(K\). Indeed, a dependence
would give a nonzero polynomial \(\sum_{i=0}^m c_i T^{q^{m-i}}\)
vanishing on the \(a_j\). This polynomial is \(\F_q\)-linear as a
function on \(K\), so it would vanish on \(q^{m+1}\) elements,
although its degree is at most \(q^m\).

For a rational representative of \(P\), the element
\(L_m(P)=\sum_j a_jP_j\) belongs to \(K^*\), and
\(L_i(P)=L_m(P)^{q^{m-i}}\). Thus \(x_i=L_i/L_0\) is defined at
every rational point, with \(x_0=1\). Recall that
\(\omega_i=(q^m-q^{m-i})/(q-1)\) for \(1\le i\le m\), and set
\(\omega_0=0\).

\begin{lemma}\label{lem:root-parametrization}
The map
\[
 P\longmapsto t(P)=L_m(P)^{-(q-1)}
\]
is a bijection from \(\PP^m(\F_q)\) onto the \(p_m\)-th roots of
unity in \(K\). Moreover, \(x_i(P)=t(P)^{\omega_i}\) for every
\(P\in\PP^m(\F_q)\) and \(1\le i\le m\).
\end{lemma}

\begin{proof}
Since \(a_0,\ldots,a_m\) form an \(\F_q\)-basis of \(K\), every
\(z\in K^*\) has a unique expression \(z=\sum_{j=0}^m a_jP_j\)
with \(P_j\in\F_q\). Two such elements \(z,z'\) give the same
projective point precisely when \(z'/z\in\F_q^*\), that is, when
\(z^{-(q-1)}=(z')^{-(q-1)}\). Thus \(t(P)\) is independent of the
representative of \(P\) and takes \(p_m\) distinct values.
Each value is a \(p_m\)-th root of unity, since
\((q-1)p_m=q^{m+1}-1=\card{K^*}\). This proves the bijection.
Finally,
\[
 x_i(P)=\frac{L_i(P)}{L_0(P)}
       =L_m(P)^{q^{m-i}-q^m}=t(P)^{\omega_i}.
\]
\end{proof}

Let \(u\in\N^m\). The monomial \(x^u=x_1^{u_1}\cdots x_m^{u_m}\)
therefore satisfies
\[
 x^u(P)=t(P)^{\wdeg_m(u)},\qquad
 \wdeg_m(u)=\sum_{i=1}^m u_i\omega_i .
\]
For \(\Delta\subseteq\N^m\), we write
\(\wdeg_m(\Delta)=\{\wdeg_m(u):u\in\Delta\}\).

Write \(\ev_Z(f)=(f(P))_{P\in Z}\). Extending scalars to \(K\) and
dividing the coordinate at each point \(P\) by \(L_0(P)^d\) preserves
the dimension of the evaluations on \(Z\). Since the \(L_i\) form a
basis of the linear forms, the resulting space in  degree \(d\)
is spanned by the \(\ev_Z(x^u)\) with \(|u|=\sum_i u_i\le d\), as
\begin{equation}\label{eq:normal-rescale}
 \frac{L_0^{d-|u|}L_1^{u_1}\cdots L_m^{u_m}}{L_0^d}=x^u .
\end{equation}

The coordinate ring of the monomial curve
\(U\mapsto(U^{\omega_1},\ldots,U^{\omega_m})\) is
\(K[U^{\omega_1},\ldots,U^{\omega_m}]\). Its monomials are the
powers \(U^e\) with \(e\in\mathcal S_m=\langle\omega_1,\ldots,\omega_m\rangle_\N\),
the semigroup obtained by considering the nonnegative integer combinations of the weights.
Since \(\omega_m-\omega_{m-1}=1\), these weights have greatest common
divisor one. Write \(e\preceq_m f\) if \(f-e\in\mathcal S_m\).
For a subset \(B\) of the Ap\'ery set \(E_m\), its upward shadow in
this order is
\[
 \nabla_{E_m}(B)=\{f\in E_m:e\preceq_m f\text{ for some }e\in B\}
                =(B+\mathcal S_m)\cap E_m.
\]
Thus \(f\in\nabla_{E_m}(B)\) if and only if \(f\in E_m\) and some
\(U^e\) with \(e\in B\) divides \(U^f\) in the coordinate ring of the
curve.
The vanishing ideal of
\(Z\subseteq\PP^m(\F_q)\) in this ring and its footprint are
\[
 \begin{aligned}
 J_Z&=\{F\in K[U^{\omega_1},\ldots,U^{\omega_m}]:
                      F(t(P))=0\text{ for every }P\in Z\},\\
 \Delta(J_Z)&=\{U^e:e\in\mathcal S_m\}
                 \setminus\{U^{\deg_U F}:0\ne F\in J_Z\}.
 \end{aligned}
\]
Here we order the powers of \(U\) by increasing exponent, and the footprint consists of the monomials that do not belong to the initial ideal of $J_Z$. 

\subsection{A particular basis of monomials}\label{ss:monomial-basis}
Define
\[
 D_m=[0,q-1]^m\ \cup\
 \bigcup_{i=1}^m
 \{(u_1,\ldots,u_{i-1},q,0,\ldots,0):u_1,\ldots,u_{i-1}\in[0,q-1]\}.
\]
The union is disjoint, so \(\card{D_m}=q^m+\sum_{i=1}^m q^{i-1}=p_m\).
We take \(\mathcal S_0=E_0=\{0\}\) and \(D_0=\{0\}\), where the
empty tuple \(0\) has weighted degree zero.
A set \(G\subseteq E_m\) is decreasing for \(\preceq_m\) if
\(f\in G\), \(e\in E_m\), and \(e\preceq_m f\) imply \(e\in G\).
We call \(\Delta\subseteq D_m\) decreasing for the semigroup order if
\(\wdeg_m(\Delta)\) is decreasing for \(\preceq_m\).
For \(Z\subseteq\PP^m(\F_q)\), let
\[
 \Delta_Z=\{u\in D_m:U^{\wdeg_m(u)}\in\Delta(J_Z)\}.
\]

\begin{lemma}\label{lem:apery-footprint}
Let \(Z\subseteq\PP^m(\F_q)\). The following statements hold.
\begin{enumerate}[label=\textup{(\roman*)},nosep]
\item\label{part:apery-bijection} The map \(u\mapsto\wdeg_m(u)\) takes \(D_m\) bijectively onto
the Ap\'ery set \(E_m\).
\item\label{part:apery-basis} A basis of \(K^{p_m}\) is given by
\[
  \bigl\{\ev_{\PP^m(\F_q)}(x^u) : u\in D_m\bigr\}.
\]
\item\label{part:apery-restriction} The map
\(u\mapsto U^{\wdeg_m(u)}\) takes \(\Delta_Z\) bijectively onto
\(\Delta(J_Z)\), and \(\card{\Delta_Z}=\card Z\).
\item\label{part:apery-decreasing} The set \(\wdeg_m(\Delta_Z)\) is decreasing for the
order \(\preceq_m\).
\end{enumerate}
\end{lemma}

\begin{proof}
\ref{part:apery-bijection}\enspace By the definition of the weights, \(q\omega_i=q^m+\omega_{i-1}\)
for \(1\le i\le m\).
Since \(p_m=q\omega_1+\omega_m\) belongs to \(\mathcal S_m\), the Ap\'ery
set $E_m$ consists of the least elements of \(\mathcal S_m\) in their
residue classes modulo \(p_m\).
Fix \(e\in E_m\). Since \(e\in\mathcal S_m\), choose \(u\in\N^m\)
with \(\wdeg_m(u)=e\). We now show how to reduce \(u\) to an element of \(D_m\) while
preserving its weighted degree.
Suppose \(u\notin D_m\) and let \(j\) be its last nonzero position.
Then \(x^u\) has a factor \(x_i^q x_j\) for some \(i\le j\).
Indeed, either a preceding entry is at least \(q\), or the last entry
is greater than \(q\). If \(j<m\), we may replace this factor by
\(x_{i-1}x_{j+1}^q\) without changing the weighted degree, since
\[
 q\omega_i+\omega_j=\omega_{i-1}+q\omega_{j+1}.
\]
The last nonzero position increases after each replacement. Hence we
either reach \(D_m\), or still have a factor \(x_i^q x_m\). In the latter case, write \(x^u=x_i^q x_m x^v\). The factor \(x_i^q x_m\) has weight \(p_m+\omega_{i-1}\), so \(\wdeg_m(u)-p_m=\omega_{i-1}+\wdeg_m(v)\in\mathcal S_m\). Thus \(\wdeg_m(u)\notin E_m\).
This proves the assertion for
\(E_m\). Since both \(D_m\) and \(E_m\) have \(p_m\) elements, the
map is bijective.

\ref{part:apery-basis}\enspace For \(f\in\mathcal S_m\), let \(r\in[0,p_m-1]\) be the remainder
of \(f\) modulo \(p_m\), and let \(\bar f\in E_m\) be the least
element of \(\mathcal S_m\) in that residue class. Then \(\bar f\le f\).
By Lemma~\ref{lem:root-parametrization}, \(t(P)^{p_m}=1\), so
\begin{equation}\label{eq:power-remainders}
 t(P)^f=t(P)^{\bar f}=t(P)^r,
\end{equation}
for every \(P\in\PP^m(\F_q)\).
As \(f\) runs through \(E_m\), its remainder runs through
\([0,p_m-1]\) exactly once. Thus the vectors \((t(P)^f)_P\) with \(f\in E_m\)
are, in some order, the vectors \((t(P)^r)_P\) with \(0\le r<p_m\),
where \(P\) ranges over \(\PP^m(\F_q)\).
A linear relation among the latter would give a polynomial
\(\sum_{r=0}^{p_m-1}c_r U^r\) vanishing at all \(p_m\) distinct
values \(t(P)\). Since its degree is less than \(p_m\), all
coefficients \(c_r\) must be zero. These \(p_m\) vectors therefore
form a basis of \(K^{p_m}\).

\ref{part:apery-restriction}\enspace A power \(U^e\) lies outside \(\Delta(J_Z)\)
precisely when its evaluation is a linear combination of the
evaluations of powers \(U^f\) with \(f\in\mathcal S_m\) and \(f<e\).
Indeed, such a relation is equivalent to a polynomial of \(J_Z\)
with leading monomial \(U^e\). For \(e\notin E_m\) the relation
already follows from~\eqref{eq:power-remainders}, since \(\bar e<e\).
Thus every monomial in \(\Delta(J_Z)\) has exponent in \(E_m\), so
\ref{part:apery-bijection} and the definition of \(\Delta_Z\) give the asserted bijection.
For \(e\in E_m\)
each earlier exponent \(f\) may be replaced by \(\bar f\le f\).
Consequently, for $u\in D_m$,
\begin{equation}\label{eq:independent-exponents}
 u\in\Delta_Z\quad\Longleftrightarrow\quad
 \ev_Z(x^u)\notin\Span_K\{\ev_Z(x^v):v\in D_m,\
                               \wdeg_m(v)<\wdeg_m(u)\}.
\end{equation}
Restricting the basis in~\ref{part:apery-basis} to \(Z\) gives a spanning set of \(K^{\card Z}\).
Retaining each vector that is independent of its predecessors gives
a basis, so \(\card{\Delta_Z}=\card Z\).

\ref{part:apery-decreasing}\enspace Suppose \(e,f\in E_m\) and \(f-e\in\mathcal S_m\).
If \(U^e\) is the leading monomial of a polynomial in \(J_Z\),
multiplication by \(U^{f-e}\) gives a polynomial in \(J_Z\) with
leading monomial \(U^f\). Hence \(f\in\wdeg_m(\Delta_Z)\) implies
\(e\in\wdeg_m(\Delta_Z)\).
\end{proof}

\begin{remark}\label{rem:coordinatewise-decreasing}
If \(\Delta\subseteq D_m\) and \(\wdeg_m(\Delta)\) is decreasing
in the semigroup order, then \(\Delta\) is coordinatewise decreasing.
Indeed, let \(u\in\Delta\) and \(0\le v\le u\) coordinatewise.
Since \(D_m\) is decreasing, \(v\in D_m\). Moreover,
\[
 \wdeg_m(u)-\wdeg_m(v)=\wdeg_m(u-v)\in\mathcal S_m.
\]
Thus \(\wdeg_m(v)\in\wdeg_m(\Delta)\), and the injectivity of
\(\wdeg_m\) on \(D_m\) gives \(v\in\Delta\).
\end{remark}

To describe the code of degree \(d\) in terms of powers of \(t\), we
first identify the exponents corresponding to monomials \(x^u\)
with \(u\in D_m\) and \(|u|\le d\). For each integer \(d\), write
\[
 E_{m,d}^{(\epsilon)}=\{e\in E_m:(q-1)e<dq^m+\epsilon\}.
\]
When \(\epsilon=1\), the definition also allows \((q-1)e=dq^m\)
to account for the constant word.
For \(\Delta\subseteq D_m\), write
\[
 N_\Delta^{(\epsilon)}(d)
   =\card{\wdeg_m(\Delta)\cap E_{m,d}^{(\epsilon)}}.
\]

\begin{proposition}\label{prop:monomial-evaluations}
Let \(Z\subseteq\PP^m(\F_q)\). If \(d\ge1\), then for every
\(u\in D_m\) we have
\[
 |u|\le d \quad\Longleftrightarrow\quad (q-1)\wdeg_m(u)<dq^m,
\]
and the set
\[
  \bigl\{\ev_Z(L_0^d x^u) :
    u\in\Delta_Z,\ \wdeg_m(u)\in E_{m,d}^{(\epsilon)}\bigr\}
\]
is a basis over \(K\) of \(C_d^{(\epsilon)}(m)|_Z\) after extension
of scalars to \(K\).
For every integer \(d\) we have
\begin{equation}\label{eq:H-equals-count}
 H_Z^{(\epsilon)}(d)=N_{\Delta_Z}^{(\epsilon)}(d).
\end{equation}
For the full set of points this gives
\(\card{E_{m,d}^{(\epsilon)}}=k_d^{(\epsilon)}(m)\).
\end{proposition}

\begin{proof}
For \(d\le0\), the only nonempty \(E_{m,d}^{(\epsilon)}\) is
\(E_{m,0}^{(1)}=\{0\}\). Since \(0\preceq_m e\) for every \(e\in E_m\),
Lemma~\ref{lem:apery-footprint}\ref{part:apery-restriction}\nobreakdash--\ref{part:apery-decreasing}
gives \(0\in\wdeg_m(\Delta_Z)\) exactly when \(Z\ne\emptyset\).
Thus \(N_{\Delta_Z}^{(1)}(0)=\min(1,\card Z)=H_Z^{(1)}(0)\).

Let \(d\ge1\). For \(u\in\N^m\) with \(|u|\le d\) we have
\((q-1)\wdeg_m(u)<dq^m\), since \((q-1)\omega_i<q^m\)
for \(1\le i\le m\). Conversely, for \(v\in D_m\) we have
\[
 q^m|v|-(q-1)\wdeg_m(v)=\sum_{i=1}^m v_iq^{m-i}\le q^m.
\]
The equality follows from the definition of the weights. The sum is
less than \(q^m\) when \(v\in[0,q-1]^m\). If \(v_i=q\), all later
entries are zero, and the sum is largest when all preceding entries
equal \(q-1\), in which case it equals \(q^m\). Thus \(|v|>d\) implies
\((q-1)\wdeg_m(v)\ge q^m(|v|-1)\ge dq^m\).
It follows that \(E_{m,d}\) consists precisely of the weights of the
vectors of \(D_m\) of degree at most \(d\). Every monomial in
\eqref{eq:normal-rescale} evaluates as a power with exponent in
\(E_{m,d}\) by~\eqref{eq:power-remainders}, since passing to the
least representative can only decrease the exponent. Since \(E_{m,d}\) is an
initial segment of \(E_m\), we may stop the construction
in~\eqref{eq:independent-exponents} after the last exponent in
\(E_{m,d}\). The vectors retained up to that point form a basis of
the span of the evaluations on \(Z\) with exponents in \(E_{m,d}\).
This proves the basis assertion for \(\epsilon=0\) and gives
\(H_Z(d)=\card{(\Delta_Z)_{\le d}}\).

If \(d=j(q-1)>0\), dividing the coordinates of the constant word
by \(L_0(P)^d\) gives the values
\[
 L_0(P)^{-d}=L_m(P)^{-dq^m}=t(P)^{jq^m}.
\]
Since \(jq^m=jq\omega_1\in\mathcal S_m\), its residue class modulo
\(p_m\) has a least representative in \(E_m\).
If \(jq^m\in E_m\), adjoining this power adds the next exponent to
\(E_{m,d}\). Otherwise its least representative is smaller and
already belongs to \(E_{m,d}\). In either case the powers available
after adjoining the constant word are indexed by
\(E_{m,d}^{(1)}\), which proves \eqref{eq:H-equals-count}.
For \(Z=\PP^m(\F_q)\) we have \(\Delta_Z=D_m\) by linear independence
on the full set of roots. Hence the cardinality of \(E_{m,d}^{(\epsilon)}\)
is \(k_d^{(\epsilon)}(m)\).
\end{proof}

\begin{remark}
By Lemma~\ref{lem:root-parametrization}, \(x^u(P)=t(P)^{\wdeg_m(u)}\).
Thus the basis of \(K^{p_m}\) in Lemma~\ref{lem:apery-footprint}\ref{part:apery-bijection}\nobreakdash--\ref{part:apery-basis}
is obtained by evaluating
\(t^e\) on \(\PP^m(\F_q)\) as \(e\) runs through the Ap\'ery set \(E_m\).
For \(d\ge1\), the basis of the code restricted to \(Z\) can likewise
be written as
\[
  \bigl\{\ev_Z(L_0^d t^e) :
    e\in E_{m,d}^{(\epsilon)},\ U^e\in\Delta(J_Z)\bigr\}.
\]
\end{remark}

For every \(Z\subseteq\PP^m(\F_q)\), the rescaled evaluation space
on \(Z\) has dimension \(H_Z(d)\) over \(K\).
Thus~\eqref{eq:max-zeros-weight} shows that scalar extension and the
rescaling in~\eqref{eq:normal-rescale} preserve the generalized Hamming
weights.
Let \(Z\) be the common
zero set of an \(r\)-dimensional subcode of the resulting degree-\(d\)
code. By row reduction in the basis indexed by \(E_{m,d}\), we may
represent a basis of the subcode by polynomials with distinct leading
exponents forming a set \(B\subseteq E_{m,d}\). Each such polynomial
belongs to \(J_Z\). If its leading monomial is \(U^e\), then multiplying
by \(U^s\) gives an element of \(J_Z\) with leading monomial \(U^{e+s}\)
for every \(s\in\mathcal S_m\). Thus the footprint of \(J_Z\) omits
all monomials indexed by \(\nabla_{E_m}(B)\).

Since \(Z\) is the common zero set of the subcode, its support has size
\(p_m-\card Z\). By Lemma~\ref{lem:apery-footprint},
\[
 p_m-\card Z=p_m-\card{\Delta(J_Z)}
 \ge \card{\nabla_{E_m}(B)}.
\]
Taking the minimum over all \(r\)-dimensional subcodes gives
\[
  d_r(\PRM_q(d,m))\ge
   \min_{\substack{B\subseteq E_{m,d}\\ \card B=r}}
       \card{\nabla_{E_m}(B)}.
\]
This is the semigroup form of the Andersen--Geil bound~\cite{AG}
(also called the Feng--Rao bound for primary codes), as
in~\cite[Eq.~(9)]{SJWei}.

\begin{remark}
Let \(d\ge1\). For \(X\subseteq\PP^m(\F_q)\), write \(G_X=\wdeg_m(\Delta_X)\).
By Proposition~\ref{prop:monomial-evaluations}, the exponents in
\(G_X\cap E_{m,d}\) index a basis of the degree-\(d\) code on \(X\)
after extending scalars and rescaling. For \(Z\subseteq X\), we have
\(J_X\subseteq J_Z\) and hence \(G_Z\subseteq G_X\). For \(1\le r\le\card{G_X\cap E_{m,d}}\),
the same argument on \(X\) shows that the minimum of \(\card{G_X\cap\nabla_{E_m}(B)}\)
over all \(B\subseteq G_X\cap E_{m,d}\) with \(|B|=r\)
gives a lower bound for its \(r\)-th
generalized Hamming weight. For \(X=\PP^m(\F_q)\), Theorem~\ref{thm:main}
shows that equality holds for every \(d\ge1\) and every
\(1\le r\le k_d(m)\).

One may also choose different weights for a given \(X\). Indeed, if
\(\gcd(b,p_m)=1\), write \(t(P)=\tau(P)^b\) in the group of \(p_m\)-th
roots of unity. By Lemma~\ref{lem:root-parametrization}, choosing
positive integers \(\eta_i\equiv b\omega_i\pmod{p_m}\) then gives
\(x_i(P)=t(P)^{\omega_i}=\tau(P)^{\eta_i}\). The resulting
semigroup may give a different bound on \(X\), once the footprint
and the exponents corresponding to the degree-\(d\) code are
computed for these weights. This gives a method to study the generalized Hamming weights of more general families of evaluation codes at subsets of the projective space. 
\end{remark}

\begin{example}
The componentwise order on \(D_m\) can give a much smaller shadow
bound. Take \(m\ge2\), \(d=q\), and \(r=1\).
The vector \((q,0,\ldots,0)\) has degree \(q\), and its only
componentwise multiple in \(D_m\) is itself. Thus the minimum
componentwise shadow has size one, while the minimum distance of
\(\PRM_q(q,m)\) is \(q^{m-1}\)~\cite[Thm.~1]{Sorensen}.
In the projective footprint bound of Beelen, Datta, and Ghorpade,
the monomial \(X_0^q\) likewise has only one projectively reduced
multiple in each degree \(s\ge q\), namely \(X_0^s\)~\cite[Sec.~2]{BDG19footprint}.
\end{example}

\subsection{Shifting sets of exponents}

To apply the affine bound, we replace a decreasing set of exponent
vectors by another decreasing set with the same cardinality and the
same $N_\Delta^{(\epsilon)}(d)$ for every $d$. 
In this set, whenever
the last coordinate is \(q-1\) or \(q\), transferring \(q-1\) from
it to an earlier coordinate equal to zero gives another vector in
the set. 

\begin{proposition}\label{prop:shifting}
Let $m\ge1$ and let $\Delta\subseteq D_m$ be decreasing for the
semigroup order. There is a set $\Gamma\subseteq D_m$, decreasing
for the same order, with $\card{\Gamma}=\card{\Delta}$ and
$N_\Gamma^{(\epsilon)}(d)=N_\Delta^{(\epsilon)}(d)$ for every integer
$d$ and each $\epsilon$ as in Section~\ref{ss:duality}.
Moreover, for $1\le i<m$, fix all coordinates other than $i,m$ in $[0,q-1]$,
and write $(a,b)$ for the vector with entries $a,b$ in positions $i,m$.
Then
\begin{equation}\label{eq:two-heights}
 (0,q-1)\in\Gamma\ \Longrightarrow\ (q-1,0)\in\Gamma,
 \qquad
 (0,q)\in\Gamma\ \Longrightarrow\ (q-1,1)\in\Gamma .
\end{equation}
\end{proposition}

\begin{proof}
Among all sets $\Gamma\subseteq D_m$ decreasing for the semigroup
order with $\card{\Gamma}=\card{\Delta}$ and satisfying the equalities
$N_\Gamma^{(\epsilon)}(d)=N_\Delta^{(\epsilon)}(d)$ in the statement,
choose one minimizing $\sum_{u\in\Gamma}\wdeg_m(u)$. Write $G=\wdeg_m(\Gamma)$.

Consider the algebra
\[
 \mathcal R=\F_q[U^{\omega_1},\ldots,U^{\omega_m}]/(U^{p_m}),\quad x_0=1,
 \qquad x_i=U^{\omega_i},\quad z=U^{q^m}.
\]
Its monomial basis is $\{U^e:e\in E_m\}$ by the definition of the
Apéry set.
Let $I=\Span_{\F_q}\{U^e:e\in E_m\setminus G\}$.
Since $G$ is decreasing for \(\preceq_m\), every monomial multiple of one of these
monomials is either zero or has exponent in $E_m\setminus G$.
Thus $I$ is an ideal of $\mathcal R$.
We shall construct automorphisms $\varphi_s$ of $\mathcal R$ and use the
minimality of $\sum_{u\in\Gamma}\wdeg_m(u)$ to prove that
$\varphi_s(I)\subseteq I$. For $s=m-i$, the expression for
$\varphi_s(x_i)$ will involve $x_i+x_m$, which will allow us to
compare the two monomials in each implication of~\eqref{eq:two-heights}.

A presentation in the generators $z,x_1,\ldots,x_m$ is given by $zx_m=0$ and
\(
 x_i^q=zx_{i-1},
\)
for $1\le i\le m$.
Indeed, $z=x_1^q$, and these relations give $x_i^q x_j=x_{i-1}x_{j+1}^q$
for $i\le j<m$ and $x_i^q x_m=0$. By the reduction in the proof of
Lemma~\ref{lem:apery-footprint}\ref{part:apery-bijection}, the presented algebra is therefore
spanned by the $x^u$ with $u\in D_m$, whose images form the monomial
basis of $\mathcal R$.

To compare the numbers $N_\Gamma^{(\epsilon)}(d)$ with the
corresponding numbers after applying $\varphi_s$, we first describe
the span of the monomials indexed by $E_{m,d}^{(\epsilon)}$.
Let $V=\Span_{\F_q}\{1,x_1,\ldots,x_m\}$. For $d>0$, the space $V^d$
is spanned by the products of at most $d$ of the $x_i$, including $1$. Each product $x^u$ with $|u|\le d$ has weighted degree less
than $dq^m/(q-1)$, since $(q-1)\omega_i<q^m$ for $1\le i\le m$.
Conversely, by Proposition~\ref{prop:monomial-evaluations}, every
$e\in E_{m,d}^{(0)}$ is the weighted degree of some $u\in D_m$
with $|u|\le d$. Hence the monomials indexed by
$E_{m,d}^{(0)}$ form a basis of $V^d$. 
When $d=j(q-1)>0$, we have
$E_{m,d}^{(1)}\setminus E_{m,d}^{(0)}=\{jq^m\}\cap E_m$.
Since $z^j=U^{jq^m}$ is zero in $\mathcal R$ if $jq^m\notin E_m$,
the monomials indexed by $E_{m,d}^{(1)}$ form a basis of $V^d+\F_q z^j$.

Fix $1\le s<m$. Write $x_i=0$ for $i>m$ and let $y_i=x_i+x_{i+s}$
for $0\le i\le m$. Since $x_s^{p_m}=(U^{p_m})^{\omega_s}=0$ in $\mathcal R$, the
inverse of $y_0=1+x_s$ is $\sum_{j=0}^{p_m-1}(-x_s)^j$. Indeed,
multiplying this sum by $1+x_s$ gives $1-(-x_s)^{p_m}=1$.
We have $y_i^q=zy_{i-1}$ for $1\le i\le m$
and $zy_m=0$. At $i+s=m+1$, the first equality uses $zx_m=0$.
Therefore
\[
 \varphi_s(x_i)=y_i/y_0,\qquad \varphi_s(z)=z/y_0^{q-1}
\]
defines an endomorphism of $\mathcal R$. The inverse of $y_0$ has constant
term one, and $\omega_{i+s}>\omega_i$ whenever $1\le i\le m-s$.
Thus multiplying the expansions of the $\varphi_s(x_i)$ gives, for
every $e\in E_m$,
\begin{equation}\label{eq:triangular-shift}
 \varphi_s(U^e)=U^e+\sum_{\substack{f\in E_m\\ f>e}}c_{e,f}U^f,
\end{equation}
with coefficients $c_{e,f}\in\F_q$.
Ordering the basis $\{U^e:e\in E_m\}$
by increasing exponent gives a triangular matrix for $\varphi_s$ with
all diagonal entries equal to one, so $\varphi_s$ is invertible.
Since $y_0,\ldots,y_m$ span $V$, we have $\varphi_s(V)=y_0^{-1}V$.
Taking $d$-th powers gives $\varphi_s(V^d)=y_0^{-d}V^d$.
Since $\varphi_s(z^j)=y_0^{-j(q-1)}z^j$, we also have
\[
 \varphi_s(V^d+\F_q z^j)=y_0^{-d}(V^d+\F_q z^j),
\]
when $d=j(q-1)$.

Let $\pi:\mathcal R\to \mathcal R/I$ be the quotient map. Fix $s$ and write
$v_e=\pi\varphi_s(U^e)$ for $e\in\mathcal S_m$. We define
\[
 G_s=\{e\in E_m:v_e\notin\Span_{\F_q}\{v_f:f\in E_m,\ f<e\}\}.
\]
We shall use the choice of $\Gamma$ to show that $G_s=G$.
If $e\in E_m\setminus G_s$, write
$v_e=\sum_{f\in E_m,\,f<e}\lambda_f v_f$ with $\lambda_f\in\F_q$.
For $w\in\mathcal S_m$ with $e+w\in E_m$, multiplying by $v_w$ gives
\[
 v_{e+w}=\sum_{\substack{f\in E_m,\ f<e\\ f+w\in E_m}}\lambda_f v_{f+w},
\]
because $v_fv_w=v_{f+w}$ and $U^{f+w}=0$ in $\mathcal R$ if $f+w\notin E_m$, since \(
U^{f+w}=U^{p_m}U^{f+w-p_m}=0
\) in $\mathcal R$.
Every exponent on the right is less than $e+w$, so $e+w\notin G_s$.
Thus $G_s$ is decreasing for the semigroup order.

By the definition of $I$, the images $\pi(U^e)$ with $e\in G$
form a basis of $\mathcal R/I$. Since $\varphi_s$ is invertible, the elements $\varphi_s(U^e)$ with
$e\in E_m$ form a basis of $\mathcal R$. Their images $v_e$ under the quotient
map $\pi$ therefore span $\mathcal R/I$. By the definition of $G_s$, retaining
each vector that is independent of the preceding ones gives the basis
$\{v_e:e\in G_s\}$ of $\mathcal R/I$. Hence $\card{G_s}=\dim(\mathcal R/I)=\card G$.
For $d>0$, the set $E_{m,d}^{(\epsilon)}$ is an initial segment of
$E_m$. The identities for $\varphi_s$ therefore give
\[
\begin{aligned}
 \card{G_s\cap E_{m,d}^{(\epsilon)}}
 &=\dim\Span_{\F_q}\{v_e:e\in E_{m,d}^{(\epsilon)}\}\\
 &=\dim\bigl(\pi(y_0)^{-d}\Span_{\F_q}
        \{\pi(U^e):e\in E_{m,d}^{(\epsilon)}\}\bigr)
 =\card{G\cap E_{m,d}^{(\epsilon)}},
\end{aligned}
\]
since $\pi(y_0)$ is a unit and the surviving monomials form a basis.
For $d\le0$ the equality follows as well, since $E_{m,d}^{(\epsilon)}$
is empty or $\{0\}$ and the decreasing sets $G_s$ and $G$ have the same cardinality.

For $e\in G$, applying $\pi$ to~\eqref{eq:triangular-shift} gives
\[
 v_e=\pi(U^e)+\sum_{\substack{f\in G\\ f>e}}c_{e,f}\pi(U^f).
\]
Since the vectors $\pi(U^e)$ with $e\in G$ are linearly independent, the preceding expression shows that
the vectors $v_e$ with $e\in G$ are linearly independent as well. In particular, for each $h\in E_m$,
\[
 \card{G\cap[0,h]}
 \le \dim\Span_{\F_q}\{v_e:e\in E_m,\ e\le h\}
 =\card{G_s\cap[0,h]},
\]
where the equality follows from the definition of $G_s$.
For $1\le j\le\card G$, taking $h$ to be the $j$-th element of $G$ shows that the $j$-th
element of $G_s$ is at most $h$. The inverse image of $G_s$ under the
bijection $\wdeg_m:D_m\to E_m$ satisfies the same conditions as
$\Gamma$. Hence the choice of $\Gamma$ gives
$\sum_{e\in G}e\le\sum_{e\in G_s}e$. The two lists must
therefore agree term by term, since a strict inequality at any index
would give $\sum_{e\in G_s}e<\sum_{e\in G}e$. Thus $G_s=G$.

Let $e\in E_m\setminus G$. Since $e\notin G_s$, the vector $v_e$ is
a linear combination of the preceding vectors. Those with indices in
$G_s=G$ span all the preceding vectors, so we may write
\[
 v_e=\sum_{\substack{g\in G\\ g<e}}\lambda_g v_g,
\]
with coefficients $\lambda_g\in\F_q$.
Also, $U^e\in I$, so $\pi(U^e)=0$. Applying $\pi$
to~\eqref{eq:triangular-shift} gives
\[
 v_e=\sum_{\substack{f\in G\\ f>e}}c_{e,f}\pi(U^f).
\]
Suppose some $\lambda_g$ is nonzero, and let $g_0$ be the smallest such
index. In the sum over $g$, the coefficient of $\pi(U^{g_0})$ is
$\lambda_{g_0}$, since this basis vector has coefficient one in $v_{g_0}$
and zero in every $v_g$ with $g>g_0$. In the sum over $f$, its
coefficient is zero since $g_0<e$. Thus every $\lambda_g$ is zero, and
$v_e=\pi(\varphi_s(U^e))=0$. Hence $\varphi_s(U^e)\in I$ for
every $e\in E_m\setminus G$. These monomials $U^e$ span $I$, so
$\varphi_s(I)\subseteq I$ for every $1\le s<m$.

Fix $1\le i<m$ and take $s=m-i$. For $b\in\{0,1\}$, let $u,u'\in D_m$
have entries
\[
 (u_i,u_m)=(q-1,b),\qquad (u'_i,u'_m)=(0,q-1+b),
\]
with $u'_\ell=u_\ell\in[0,q-1]$ for $1\le \ell<m$ with $\ell\ne i$.
Suppose $u\notin\Gamma$. Then
$x^u\in I$, so $\varphi_s(x^u)\in I$ since $\varphi_s(I)\subseteq I$.
Multiplying by $y_0^{|u|}$ gives
\[
\begin{aligned}
 y_0^{|u|}\varphi_s(x^u)
 =y_0^{|u|}\prod_{\ell=1}^m\varphi_s(x_\ell)^{u_\ell}
 =y_0^{|u|}\prod_{\ell=1}^m
   \left(\frac{x_\ell+x_{\ell+s}}{y_0}\right)^{u_\ell}
 =\prod_{\ell=1}^m(x_\ell+x_{\ell+s})^{u_\ell}\in I.
\end{aligned}
\]
To prove the contrapositive of~\eqref{eq:two-heights}, it remains
to show that $u'\notin\Gamma$, or equivalently that $x^{u'}\in I$.
Since $I$ is spanned by monomials, it suffices to show that $x^{u'}$
occurs with nonzero coefficient in the displayed product.
Since $i+s=m$ and $u_i=q-1$, the factor at position $i$ is
$(x_i+x_m)^{q-1}$. Choosing $x_m$ from each of its $q-1$ copies
of $x_i+x_m$ gives $x_m^{q-1}$. At position $m$ the factor is already
$x_m^b$, since $u_m=b$ and $x_{m+s}=0$. Choosing $x_\ell$ from each
copy of $x_\ell+x_{\ell+s}$ at the remaining positions therefore gives
\[
 \left(\prod_{\ell\ne i,m}x_\ell^{u_\ell}\right)x_m^{q-1}x_m^b
 =\left(\prod_{\ell\ne i,m}x_\ell^{u_\ell}\right)x_m^{q-1+b}
 =x^{u'}.
\]

We show that no other choice gives a term of the same weight.
The required increase from the weight of $u$ is
$(q-1)(\omega_m-\omega_i)$. For $\ell<i$, even one replacement
of $x_\ell$ by $x_{\ell+s}$ increases the weight by
$q^{i-\ell}(\omega_m-\omega_i)>(q-1)(\omega_m-\omega_i)$.
For $\ell>i$, we have $x_{\ell+s}=0$. Thus only replacements at $i$
can contribute to the required weight, and each increases it by
$\omega_m-\omega_i$. Thus the choice described above is the only one that gives
a term of weight $\wdeg_m(u')$. Since $u'\in D_m$, the monomial
$x^{u'}$ belongs to the basis of $\mathcal R$ and occurs in the product with
coefficient one. Hence $x^{u'}\in I$, as required.
\end{proof}

\subsection{Complements of sets of exponents}
Equation~\eqref{eq:restrictiondual} relates \(H_Z^{(\epsilon)}(d)\)
to \(H_{Z^c}^{(\epsilon^\perp)}(d^\perp)\).
In Section~\ref{sec:dimensioninduction} we shall use the analogous
relation for sets of exponents decreasing for \(\preceq_m\).
To obtain a decreasing set again, we take the complement in \(E_m\) and then apply the
reflection \(e\mapsto mq^m-e\).

\begin{proposition}\label{prop:reflection}
The map $R(e)=mq^m-e$ permutes the Ap\'ery set $E_m$. For $\Delta\subseteq D_m$ define
$\Delta^\perp\subseteq D_m$ by
\[
 \wdeg_m(\Delta^\perp)=R\bigl(E_m\setminus\wdeg_m(\Delta)\bigr).
\]
If $\wdeg_m(\Delta)$ is decreasing for the semigroup order on $E_m$,
so is $\wdeg_m(\Delta^\perp)$.
For every $\Delta\subseteq D_m$ and every integer $d$, let
$d^\perp=m(q-1)-d$ and take $\epsilon,\epsilon^\perp$ as in
Section~\ref{ss:duality}. Then
\begin{equation}\label{eq:footprintdual}
 N_\Delta^{(\epsilon)}(d)
   =\card\Delta-k_{d^\perp}^{(\epsilon^\perp)}(m)
                +N_{\Delta^\perp}^{(\epsilon^\perp)}(d^\perp).
\end{equation}
\end{proposition}

\begin{proof}
For $m\ge1$, the identities $q\omega_i-\omega_{i-1}=q^m$ give
\[
 (q-1)\sum_{i=1}^{j-1}\omega_i+q\omega_j=jq^m,
\]
for $1\le j\le m$.
For $j=m$ the left-hand side
is the weight of $(q-1,\ldots,q-1,q)\in D_m$, so $mq^m\in E_m$.
Given $e\in E_m$, write $e=\wdeg_m(u)$ with $u\in D_m$. If $u\ne0$
and $j$ is its last nonzero position, then $u_i\le q-1$ for $i<j$
and $u_j\le q$. Since $e=\sum_{i=1}^j u_i\omega_i$, we have
\[
 jq^m-e=\sum_{i=1}^{j-1}(q-1-u_i)\omega_i+(q-u_j)\omega_j
       \in\mathcal S_m,
\]
as all the coefficients are nonnegative. Since $q^m=q\omega_1\in\mathcal S_m$,
\[
 R(e)=mq^m-e=(m-j)q^m+(jq^m-e)\in\mathcal S_m.
\]
For $e=0$ we already have $R(0)=mq^m\in E_m$.
If $R(e)-p_m$ belonged to $\mathcal S_m$, adding
$e$ would give $mq^m-p_m\in\mathcal S_m$, contrary to $mq^m\in E_m$. Thus, $R(E_m)\subseteq E_m$, and $R(R(e))=e$ gives $R(E_m)= E_m$.
Since $R(e)-R(f)=f-e$, the map $R$ reverses the order defined by differences
in $\mathcal S_m$, and it takes the complement of a decreasing set
to a decreasing set.

For $e\in E_m$ we have
\[
 (q-1)R(e)-d^\perp q^m=dq^m-(q-1)e.
\]
When $q-1\nmid d$, the right-hand side cannot be zero since
$q-1$ and $q^m$ are relatively prime. When $q-1\mid d$ and $(q-1)e=dq^m$, exactly one of
$e\in E_{m,d}^{(\epsilon)}$ and $R(e)\in E_{m,d^\perp}^{(\epsilon^\perp)}$
holds, since $\epsilon^\perp=1-\epsilon$.
It follows that $R$ maps $E_m\setminus E_{m,d}^{(\epsilon)}$ onto
$E_{m,d^\perp}^{(\epsilon^\perp)}$. The $\card\Delta-N_\Delta^{(\epsilon)}(d)$
exponents of $\wdeg_m(\Delta)$ outside $E_{m,d}^{(\epsilon)}$ thus
correspond to the elements of $E_{m,d^\perp}^{(\epsilon^\perp)}$
outside $\wdeg_m(\Delta^\perp)$. On the full point set,
\eqref{eq:H-equals-count} gives
$\card{E_{m,d^\perp}^{(\epsilon^\perp)}}=k_{d^\perp}^{(\epsilon^\perp)}(m)$
for every integer $d^\perp$, giving~\eqref{eq:footprintdual}.
\end{proof}

\begin{remark}
For every $Z\subseteq\PP^m(\F_q)$ we have $(\Delta_Z)^\perp=\Delta_{Z^c}$. Indeed, let $e\in E_m$. If $U^e$ and $U^{R(e)}$ were absent
from the footprints on $Z$ and $Z^c$, respectively, there would be monic
polynomials of these degrees in $J_Z$ and $J_{Z^c}$. Their product would
vanish on every rational point and have leading monomial $U^{mq^m}$.
This contradicts $mq^m=R(0)\in E_m$, since $E_m$ indexes the footprint
on the full set. Thus $(\Delta_Z)^\perp\subseteq\Delta_{Z^c}$, and both
sets have $p_m-\card Z$ elements.
\end{remark}

\section{Bounds for decreasing sets of exponent vectors}
\label{sec:decreasingsets}

For $k\ge0$, write the elements of $[0,q-1]^k\times[0,q]$ as $(v,y)$, with
$v=(v_{k-1},\ldots,v_0)$, so the total degree of $(v,y)$ is $|v|+y$.
For $0\le n\le(q+1)q^k$, let $I_k(n)$ be the set of the first $n$ vectors in increasing order
of
\[
                      q^k y+(v_{k-1},\ldots,v_0)_q.
\]
Thus we first compare $y$, and for a fixed $y$ we compare the vectors
$v$ in lexicographic order. We use the two implications
in~\eqref{eq:two-heights} in the following form.

\begin{theorem}\label{thm:mixedbox}
Let $\Lambda\subseteq[0,q-1]^k\times[0,q]$ be a coordinatewise
decreasing set with $|\Lambda|=n$.
For each $0\le i<k$, fix all coordinates other than $v_i$ and $y$,
and write $(a,b)$ for the vector with entries $a,b$ in these two
positions. Suppose that
\begin{equation}\label{eq:exponentcondition}
 (0,y)\in\Lambda\quad\Longrightarrow\quad
 (q-1,y-q+1)\in\Lambda,
\end{equation}
for $y\in\{q-1,q\}$.
Then for every integer $d$,
\[
 \card{\Lambda_{\le d}}\ge\card{I_k(n)_{\le d}}
   =\begin{cases}
       A(n,d),& n\le q^{k+1},\\
       A(q^{k+1},d)+A(n-q^{k+1},d-q),& n>q^{k+1}.
     \end{cases}
\]
\end{theorem}

\begin{proof}
The first $q^{k+1}$ vectors in this order form $[0,q-1]^{k+1}$.
The index of each such vector $(v,y)$, starting at zero, is
$i=(y,v_{k-1},\ldots,v_0)_q$, so its degree is $\sigma_q(i)$. The remaining vectors $(v,q)$ are ordered by
$v$ and have degree $q+|v|$. This gives the stated expression for
$\card{I_k(n)_{\le d}}$.

We prove the inequality by induction on $k$. For $k=0$, a decreasing
subset of $[0,q]$ consists of its first $n$ elements. Suppose $k\ge1$.
For $t\in[0,q-1]$, let $\Lambda_t\subseteq[0,q-1]^{k-1}\times[0,q]$
consist of the vectors of $\Lambda$ with $v_{k-1}=t$, after omitting the first coordinate,
and let $n_t=\card{\Lambda_t}$. Each $\Lambda_t$ is decreasing and
satisfies~\eqref{eq:exponentcondition} in its remaining coordinates.
As in the compression argument of Clements and Lindstr{\"o}m~\cite{CL},
we replace each $\Lambda_t$ by the initial segment $I_{k-1}(n_t)$ of the
same size and restore the
first coordinate $t$ to its vectors. Denote the resulting set by $\Lambda'$. Since $\Lambda_0\supseteq\cdots\supseteq\Lambda_{q-1}$,
we have $n_0\ge\cdots\ge n_{q-1}$, so the sets $I_{k-1}(n_t)$ are also
nested. Each is decreasing, and hence $\Lambda'$ is decreasing. It has
cardinality $n$. Applying the induction hypothesis in degree $d-t$
and summing over $0\le t\le q-1$ gives
$\card{\Lambda_{\le d}}\ge\card{\Lambda'_{\le d}}$.

Among the vectors of $\Lambda_0$, at most $(q-1)q^{k-1}$ have $y<q-1$.
Those with $y=q-1$ or $y=q$ give distinct vectors of $\Lambda_{q-1}$
by~\eqref{eq:exponentcondition} with $i=k-1$, since their last coordinates
become $0$ and $1$, respectively, and all the intervening coordinates
are preserved. Therefore
\[
                  n_0\le(q-1)q^{k-1}+n_{q-1}.
\]
If $n_0\le q^k$, then every $I_{k-1}(n_t)$ is contained in
$[0,q-1]^k$. Thus $\Lambda'\subseteq[0,q-1]^{k+1}$, and
\eqref{eq:affinedecreasing} gives
$\card{\Lambda'_{\le d}}\ge A(n,d)=\card{I_k(n)_{\le d}}$.

If $n_0>q^k$, then $n_{q-1}>q^{k-1}$. Each $I_{k-1}(n_t)$ therefore
contains all $q^{k-1}$ vectors with $y=0$. Both $\Lambda'$ and $I_k(n)$
contain all $q^k$ vectors with $y=0$. Delete these vectors from both
sets and subtract one from the last coordinate of every remaining vector.
For $\Lambda'$ this gives a decreasing subset of $[0,q-1]^{k+1}$
of cardinality $n-q^k$. For $I_k(n)$ it gives the first $n-q^k$ vectors
of $[0,q-1]^{k+1}$ in the indicated order. The deleted vectors
contribute $A(q^k,d)$ to both counts. Applying~\eqref{eq:affinedecreasing}
to the translated vectors in degree $d-1$ gives
\[
 \card{\Lambda'_{\le d}}
 \ge A(q^k,d)+A(n-q^k,d-1)=\card{I_k(n)_{\le d}}.
 \qedhere
\]
\end{proof}

To compare a set of exponents in $D_m$ with sets in smaller
dimensions, we use the following two maps from $D_{m-1}$ to $D_m$.
For $m\ge1$, the first map sends $u$ to $(u,0)$, and its image
consists of the vectors of $D_m$ with last entry zero. For the second
map, let $\phi_m(0)=q\mathbf e_1$. If $u\ne0$ and $i$ is its last nonzero
position, let
\[
 \phi_m(u)=(u,0)-\mathbf e_i+q\mathbf e_{i+1},
\]
where the $\mathbf e_i$ are the coordinate vectors in $\N^m$, for $1\leq i \leq m$.
The map $\phi_m$ is a bijection onto the vectors with an entry equal
to $q$. 
The definitions of the weights and the identity
$q\omega_{i+1}=q^m+\omega_i$ give
\begin{equation}\label{eq:two-inclusions}
 \wdeg_m(u,0)=q\wdeg_{m-1}(u),\qquad
 \wdeg_m(\phi_m(u))=q^m+q\wdeg_{m-1}(u).
\end{equation}

The two numerical bounds below use the number of vectors with last
coordinate zero and the number among these with an entry equal to $q$.

\begin{lemma}\label{lem:twoestimates}
Let $m\ge2$ and $\Delta\subseteq D_m$, with $n=\card{\Delta}\le q^m$.
Suppose that $\wdeg_m(\Delta)$ is decreasing in the semigroup order
on $E_m$ and that $\Delta\cap\bigl([0,q-1]^{m-1}\times[0,q]\bigr)$
satisfies~\eqref{eq:exponentcondition}.
Let
\[
 \Delta_0=\{u\in D_{m-1}:(u,0)\in\Delta\},\qquad
 \Pi=\phi_{m-1}^{-1}(\Delta_0),
\]
and write $n_{m-1}=\card{\Delta_0}$ and $n_{m-2}=\card{\Pi}$.
For $d\ge1$ and each allowed $\epsilon$ we have
\begin{align}
 N_\Delta^{(\epsilon)}(d)
    &\ge A(n-n_{m-2},d)+N_\Pi^{(\epsilon)}(d-q+1),\label{eq:firstcoordinates}\\
 N_\Delta^{(\epsilon)}(d)
    &\ge N_{\Delta_0}^{(\epsilon)}(d)+A(n-n_{m-1},d-1).\label{eq:lastcoordinate}
\end{align}
If $n>0$, then
\begin{equation}\label{eq:spacing}
                              q\,n_{m-2}<n_{m-1} .
\end{equation}
\end{lemma}

\begin{proof}
The weights of $\Delta_0$ and $\Pi$ are decreasing in their respective
semigroup orders. Indeed, each map in~\eqref{eq:two-inclusions} multiplies
differences of weights by $q$, and $q\mathcal S_{j-1}\subseteq\mathcal S_j$
for every $j\ge1$.
The vectors of $\Delta$ having an entry equal to $q$ among the first
$m-1$ coordinates are precisely the vectors $(\phi_{m-1}(u),0)$
with $u\in\Pi$. Write $e=\wdeg_{m-2}(u)$.
By~\eqref{eq:two-inclusions}, the weight of $(\phi_{m-1}(u),0)$ is $q^m+q^2e$.
Substituting this weight in the definition of $N_\Delta^{(\epsilon)}(d)$ gives
\[
\begin{aligned}
 (q-1)(q^m+q^2e)<dq^m+\epsilon
 &\iff q^2(q-1)e<q^2(d-q+1)q^{m-2}+\epsilon\\
 &\iff (q-1)e<(d-q+1)q^{m-2}+\epsilon.
\end{aligned}
\]
The last equivalence uses $\epsilon\in\{0,1\}$.
Thus these vectors contribute $N_\Pi^{(\epsilon)}(d-q+1)$ in total.
By Remark~\ref{rem:coordinatewise-decreasing}, $\Delta$ is coordinatewise
decreasing. Hence the vectors of $\Delta$ whose first $m-1$ entries
are all less than $q$ form a coordinatewise decreasing set. This set has
$n-n_{m-2}\le q^m$ elements and satisfies~\eqref{eq:exponentcondition}
by hypothesis.
Theorem~\ref{thm:mixedbox} gives at least $A(n-n_{m-2},d)$ elements of total
degree at most $d$. This proves \eqref{eq:firstcoordinates}.

The vectors of $\Delta$ with last coordinate zero are $(u,0)$ with
$u\in\Delta_0$. If $e=\wdeg_{m-1}(u)$, then $(u,0)$ has weight $qe$
by~\eqref{eq:two-inclusions}, and
\[
 (q-1)qe<dq^m+\epsilon
 \quad\Longleftrightarrow\quad
 (q-1)e<dq^{m-1}+\epsilon.
\]
For $\epsilon=0$ this follows by dividing by $q$. For $\epsilon=1$,
the left inequality is equivalent to $(q-1)qe\le dq^m$, and we may
again divide by $q$. Thus these vectors contribute $N_{\Delta_0}^{(\epsilon)}(d)$. From each
remaining vector subtract the last coordinate vector $\mathbf e_m$. Since
$\Delta$ is coordinatewise decreasing, the resulting vectors form a decreasing subset
of $[0,q-1]^m$ of cardinality $n-n_{m-1}$. By
\eqref{eq:affinedecreasing}, at least $A(n-n_{m-1},d-1)$ have total degree
at most $d-1$. Adding $\mathbf e_m$ back gives \eqref{eq:lastcoordinate}.

The $n_{m-2}$ vectors of $\Delta_0$ with an entry equal to $q$ have this
entry in their last nonzero position. In each such vector replace
that entry by each integer in $[1,q]$. Since $\Delta_0$ is coordinatewise
decreasing, all these vectors belong to $\Delta_0$. The resulting $q\,n_{m-2}$
nonzero vectors are distinct, since replacing the last nonzero entry
by $q$ recovers the original vector. If $n>0$, then $0\in\Delta_0$ as well, proving
\eqref{eq:spacing}.
\end{proof}

\section{The minimum Hilbert function in projective space}
\label{sec:dimensioninduction}

For a fixed degree $d$, we ask how few independent conditions $n$
rational points of $\PP^m$ can impose on forms of degree $d$.
We shall show that if a projective subspace defined over $\F_q$
contains at least $n$ rational points, then a set attaining this
minimum can be chosen inside that subspace. To compute the minimum
recursively, we place points in an affine chart and determine how
many additional conditions are imposed by the points at infinity.

\subsection{The minimum Hilbert function and its recursion}\label{ss:minimum-recursion}

For $n\ge0$, let $k$ be the least nonnegative integer with $n\le p_k$.
For every integer $d$ and every allowed choice of $\epsilon$, define
\[
 h_d^{(\epsilon)}(n)
   =\min_{\substack{Z\subseteq\PP^k(\F_q)\\ \card Z=n}} H_Z^{(\epsilon)}(d).
\]
For any ambient dimension $m$ with $n\le p_m$, the minimum of
$H_Z^{(\epsilon)}(d)$ over sets $Z\subseteq\PP^m(\F_q)$ with $|Z|=n$
is $\mu_{C_d^{(\epsilon)}(m)}(n)$ by the definition of $\mu_C$ in
Remark~\ref{rem:weights-from-restrictions}.

For a linear code $C$ of length $N$ and $0\le n\le N$, complementation of coordinate sets gives
\begin{equation}\label{eq:minrestrictiondual}
 \mu_C(n)=n-\dim C^\perp+\mu_{C^\perp}(N-n).
\end{equation}
Indeed, $\dim(C|_Z)=\card Z-\dim C^\perp+\dim(C^\perp|_{Z^c})$
by~\eqref{eq:shortendual}. For $C=C_d^{(\epsilon)}(m)$, its dual is
$C_{m(q-1)-d}^{(\epsilon^\perp)}(m)$ by~\eqref{eq:codedual}.

For unions of parallel affine spaces the drop in degree at infinity
is computed in~\cite[Lem.~6.2 and App.~A]{SJ}. We shall use the
following consequence of shortening to a hyperplane.

\begin{lemma}\label{lem:familyrestriction}
Let $\mathcal U$ be an affine chart in $\PP^k$ with hyperplane at infinity
$\mathcal H$. Suppose $Y\subseteq \mathcal U(\F_q)$ contains all the affine
rational points of a projective subspace $\mathcal V$ of dimension $s$
defined over $\F_q$, where $s\ge1$ and $\mathcal V\not\subseteq\mathcal H$.
For $d\ge1$ and every $T\subseteq(\mathcal V\cap\mathcal H)(\F_q)$,
we have
\[
 H_{Y\cup T}^{(\epsilon)}(d)
       =H_Y^{(\epsilon)}(d)+H_T^{(\epsilon)}(d-q+1).
\]
\end{lemma}

\begin{proof}
Choose a basis $c_1,\ldots,c_a$ of $C_d^{(\epsilon)}(k)$ and form
the evaluation matrix $(c_i(P))_{1\le i\le a,\,P\in Y\cup T}$,
with the columns indexed by $Y$ first. These columns have rank
$H_Y^{(\epsilon)}(d)$. Row reduction on these columns gives $H_Y^{(\epsilon)}(d)$
pivot rows. The remaining rows vanish on $Y$, so the additional rank is the
number of independent conditions that $T$ imposes on codewords
vanishing on $Y$.

A codeword vanishing on $Y$ restricts to a codeword on $\mathcal V$
supported on $\mathcal V\cap\mathcal H$. By~\eqref{eq:hyperplaneshortening}
in $\mathcal V$, the restrictions to $T$ of all codewords on $\mathcal V$
with this support constraint span a space of dimension
$H_T^{(\epsilon)}(d-q+1)$. This gives the upper bound for the
additional rank.

Conversely, every codeword on $\PP^k$ supported on $\mathcal H$
vanishes on $Y$. By~\eqref{eq:hyperplaneshortening} in $\PP^k$,
the restrictions of these codewords to $T$ already span a space
of dimension $H_T^{(\epsilon)}(d-q+1)$.
\end{proof}

Now we take the affine points to be a set of the form \(\mathcal L_j(t)\)
and use Lemma~\ref{lem:familyrestriction} to compute the contribution
of the points at infinity in the configurations used for the recursion.
We also give an upper bound for the additional conditions imposed by
adding affine points to a set at infinity.

\begin{lemma}\label{lem:affinechartsets}
In each projective space, let $\mathcal U$ be the affine chart $X_0\ne0$
and let $\mathcal H$ be its hyperplane at infinity, given by $X_0=0$.
\begin{enumerate}[label=\textup{(\roman*)}]
\item Let $d\ge1$, $k\ge2$, $q^{k-1}\le a\le q^k$, and
$0\le c\le p_{k-2}$. There exists $Z\subseteq\PP^k(\F_q)$ with
$|Z|=a+c$ such that
\begin{equation}\label{eq:axisconfiguration}
 H_Z^{(\epsilon)}(d)=A(a,d)+h_{d-q+1}^{(\epsilon)}(c).
\end{equation}
\item\label{part:fullaffinechart} Let $d\ge1$, $k\ge1$, and
$Y=\mathcal U(\F_q)$. For every $T\subseteq\mathcal H(\F_q)$, we have
\[
 H_{Y\cup T}^{(\epsilon)}(d)=A(q^k,d)+H_T^{(\epsilon)}(d-q+1).
\]
\item For every integer $d$, $j\ge0$, $0\le v\le p_j$, and
$0\le t\le q^{j+1}$, we have
\begin{equation}\label{eq:globalinc}
 \mu_{C_d^{(\epsilon)}(j+1)}(v+t)
 \le \mu_{C_d^{(\epsilon)}(j)}(v)+A(t,d).
\end{equation}
\end{enumerate}
\end{lemma}

\begin{proof}
For (i), take $Y=\mathcal L_k(a)$ in $\mathcal U$. Let $\alpha$
be the first value in the ordering of the first affine coordinate
$X_1/X_0$, and take $\mathcal V$ to be the projective hyperplane
$X_1=\alpha X_0$. The first $q^{k-1}$ points of the chart are precisely
the rational points of $\mathcal V\setminus\mathcal H$, so $Y$ contains
all of them. Choose $T$ with $|T|=c$ attaining $h_{d-q+1}^{(\epsilon)}(c)$.
Since $c\le p_{k-2}$, we may embed $T$ in $\mathcal V\cap\mathcal H$, the
projective subspace of dimension $k-2$ given by $X_0=X_1=0$.
Let $Z=Y\cup T$, so $|Z|=a+c$. Lemma~\ref{lem:familyrestriction} gives
$H_Z^{(\epsilon)}(d)=H_Y^{(\epsilon)}(d)+H_T^{(\epsilon)}(d-q+1)$.
On $\mathcal U$, the form $X_0^d$ evaluates to the constant word, so adjoining
$\mathbf1$ does not change the restriction to $Y$.
Thus Lemma~\ref{lem:affinehilbert} gives $H_Y^{(\epsilon)}(d)=A(a,d)$.

For (ii), take $\mathcal V=\PP^k$ in Lemma~\ref{lem:familyrestriction}
and use $H_Y^{(\epsilon)}(d)=A(q^k,d)$ for the full affine chart.

For (iii), in $\PP^{j+1}$ choose $T\subseteq\mathcal H(\F_q)$ with
$|T|=v$ attaining $\mu_{C_d^{(\epsilon)}(j)}(v)$. Adding $\mathcal L_{j+1}(t)$
in the affine chart imposes at most $A(t,d)$ further conditions by
Lemma~\ref{lem:affinehilbert} and subadditivity of the Hilbert function under unions.
\end{proof}

Lemma~\ref{lem:affinechartsets} gives upper bounds for the minimum
Hilbert function. We obtain matching lower bounds by induction on the
ambient dimension, using the estimates for decreasing sets of exponents
from Section~\ref{sec:decreasingsets}.

\begin{theorem}\label{thm:family}
Let $m\ge0$, $0\le n\le p_m$, and let $d$ be an integer with
$\epsilon$ as in Section~\ref{ss:duality}. For every subset $\Delta\subseteq D_m$ with $|\Delta|=n$
whose weights are decreasing in the semigroup order on $E_m$, we have
\begin{equation}\label{eq:target}
 N_\Delta^{(\epsilon)}(d)\ge h_d^{(\epsilon)}(n).
\end{equation}
Consequently, the minimum over $Z\subseteq\PP^m(\F_q)$ with $|Z|=n$
is independent of the ambient dimension $m$ whenever $n\le p_m$.
More precisely,
\[
 \mu_{C_d^{(\epsilon)}(m)}(n)
 =\min_{\substack{Z\subseteq\PP^m(\F_q)\\ \card Z=n}}
      H_Z^{(\epsilon)}(d)
 =h_d^{(\epsilon)}(n).
\]
Let $d\ge1$ and let $k$ be the least dimension with $n\le p_k$.
Then
\begin{equation}\label{eq:varypoints}
 h_d^{(\epsilon)}(n)
 =\min_{0\le c\le p_{k-2}}
      \{A(n-c,d)+h_{d-q+1}^{(\epsilon)}(c)\},
\end{equation}
for $k\ge2$ and $p_{k-1}<n<q^k$. Writing $n=q^k+b$, we also have
\begin{equation}\label{eq:fullaffine}
 h_d^{(\epsilon)}(q^k+b)
 =A(q^k,d)+h_{d-q+1}^{(\epsilon)}(b),
\end{equation}
for $k\ge1$ and $0\le b\le p_{k-1}$.
\end{theorem}

\begin{proof}
We proceed by induction on \(m\), for all integers \(d\) and all
allowed choices of \(\epsilon\). The cases \(n=0\) and \(d\le0\) follow from the definitions of
\(N_\Delta^{(\epsilon)}(d)\) and \(h_d^{(\epsilon)}(n)\), using
\(0\in\wdeg_m(\Delta)\) when \(n>0\). Thus we may assume \(n,d\ge1\).
In each positive dimension, \eqref{eq:target} implies the asserted
equality of the minima. Indeed, let $Z\subseteq\PP^m(\F_q)$ with $|Z|=n$. By
Lemma~\ref{lem:apery-footprint}\ref{part:apery-restriction}\nobreakdash--\ref{part:apery-decreasing} and Proposition~\ref{prop:monomial-evaluations},
$\Delta_Z$ has $n$ elements, its weights are decreasing in the semigroup
order, and $H_Z^{(\epsilon)}(d)=N_{\Delta_Z}^{(\epsilon)}(d)$.
Applying~\eqref{eq:target} to $\Delta_Z$ gives
$H_Z^{(\epsilon)}(d)\ge h_d^{(\epsilon)}(n)$. Taking the minimum over
all such $Z$ gives $\mu_{C_d^{(\epsilon)}(m)}(n)\ge h_d^{(\epsilon)}(n)$.
For the reverse inequality, let $k$ be the least dimension with $n\le p_k$
and choose $T\subseteq\PP^k(\F_q)$ with $|T|=n$ attaining $h_d^{(\epsilon)}(n)$. Let $T'$ be the image of $T$ under a linear embedding
of $\PP^k$ into $\PP^m$.
By Section~\ref{ss:duality}, we have
$H_{T'}^{(\epsilon)}(d)=H_T^{(\epsilon)}(d)=h_d^{(\epsilon)}(n)$.
Hence $\mu_{C_d^{(\epsilon)}(m)}(n)\le h_d^{(\epsilon)}(n)$.

For \(n=1\), the only decreasing set of this size is \(\{0\}\),
and both sides of~\eqref{eq:target} equal one.
On $\PP^1$, a nonempty
decreasing set $\Delta\subseteq D_1$ is $[0,n-1]$. For $d>0$ we have
$N_\Delta^{(0)}(d)=\min(n,d+1)$ and, when $q-1\mid d$,
$N_\Delta^{(1)}(d)=n$. These values equal $H_T^{(\epsilon)}(d)$ for every
$T\subseteq\PP^1(\F_q)$ with $\card T=n$.
For \(1\le z\le q\), these values give \(h_d^{(\epsilon)}(z)=A(z,d)\),
since \(A(z,d)=\min(z,d+1)\) and \(\epsilon=1\) requires \(d\ge q-1\).
For \(n=q+b\) with \(b\in\{0,1\}\), applying
Lemma~\ref{lem:affinechartsets}\ref{part:fullaffinechart} to the full
affine chart and \(b\) points at infinity gives~\eqref{eq:fullaffine}
for \(k=1\).

Suppose $m\ge2$ and assume the theorem in smaller dimensions.
We first consider $p_{m-1}<n<q^m$, where $m$ is the least dimension
with $n\le p_m$, and then $2\le n\le p_{m-1}$. The remaining range
$q^m\le n\le p_m$ will follow by passing to the complement.

Write $d'=d-q+1$. We begin with two bounds valid for $2\le n<q^m$.
By Proposition~\ref{prop:shifting},
we may assume that $\Delta\cap\bigl([0,q-1]^{m-1}\times[0,q]\bigr)$
satisfies~\eqref{eq:exponentcondition},
since the replacement preserves $\card\Delta$ and $N_\Delta^{(\epsilon)}(d)$. We can therefore apply Lemma~\ref{lem:twoestimates}.
The two smaller sets in that lemma are decreasing for their semigroup
orders. By induction in dimensions $m-2$ and $m-1$, we obtain
\begin{align}
 N_\Delta^{(\epsilon)}(d)
    &\ge A(n-n_{m-2},d)+h_{d'}^{(\epsilon)}(n_{m-2}),\label{eq:induction-m-minus-two}\\
 N_\Delta^{(\epsilon)}(d)
    &\ge h_d^{(\epsilon)}(n_{m-1})+A(n-n_{m-1},d-1),\label{eq:induction-m-minus-one}
\end{align}
with $n_{m-2}\le p_{m-2}$, $n_{m-1}\le p_{m-1}$ and $q\,n_{m-2}<n_{m-1}\le n$.

\smallskip
\noindent\textit{Case 1 ($p_{m-1}<n<q^m$).} For every $0\le c\le p_{m-2}$ we have
$q^{m-1}<n-c<q^m$. Since $p_{m-1}<n\le p_m$, the minimum defining $h_d^{(\epsilon)}(n)$
is taken in $\PP^m(\F_q)$. The construction in~\eqref{eq:axisconfiguration}
therefore gives
\[
 h_d^{(\epsilon)}(n)\le\min_{0\le c\le p_{m-2}}
    \{A(n-c,d)+h_{d'}^{(\epsilon)}(c)\}.
\]
Since $0\le n_{m-2}\le p_{m-2}$, the term at $c=n_{m-2}$ occurs in
this minimum. Hence~\eqref{eq:induction-m-minus-two} gives
\[
 N_\Delta^{(\epsilon)}(d)
 \ge A(n-n_{m-2},d)+h_{d'}^{(\epsilon)}(n_{m-2})
 \ge \min_{0\le c\le p_{m-2}}\{A(n-c,d)+h_{d'}^{(\epsilon)}(c)\}
 \ge h_d^{(\epsilon)}(n).
\]
This proves~\eqref{eq:target}. Now choose $Z$ with $|Z|=n$ attaining
$h_d^{(\epsilon)}(n)$, and apply the preceding chain to the set $\Gamma$
given by Proposition~\ref{prop:shifting} for $\Delta_Z$. Its left-hand
side is
\[
 N_\Gamma^{(\epsilon)}(d)=N_{\Delta_Z}^{(\epsilon)}(d)
 =H_Z^{(\epsilon)}(d)=h_d^{(\epsilon)}(n).
\]
Hence the minimum over $c$ equals $h_d^{(\epsilon)}(n)$,
proving~\eqref{eq:varypoints}.

\smallskip
\noindent\textit{Case 2 ($2\le n\le p_{m-1}$).} Let $k$ be the least dimension
with $n\le p_k$. For $p_{k-1}<z\le n$, let $\beta(z)=\max\{p_{k-2},z-q^k\}$.
Since $1\le k<m$, we may use the induction hypothesis in dimension $k$ to show that
\begin{equation}\label{eq:choicesatinfinity}
 h_d^{(\epsilon)}(z)
   =\min_{0\le c\le \beta(z)}\{A(z-c,d)+h_{d'}^{(\epsilon)}(c)\}.
\end{equation}
We shall apply this formula at $z=n$ and, in Case~2(b), also at
$z=n_{m-1}$. For the latter we shall need a minimizing $c$ with
$q^{k-1}\le z-c\le q^k$.

For \(z<q^k\), we have \(\beta(z)=p_{k-2}\). If \(k\ge2\),
\eqref{eq:choicesatinfinity} is precisely~\eqref{eq:varypoints}.
If \(k=1\), then \(\beta(z)=0\) and the base case gives
\(h_d^{(\epsilon)}(z)=A(z,d)\).
In either case, \(q^{k-1}\le z-c\le q^k\) for every
\(0\le c\le p_{k-2}\).

For $z\ge q^k$, write $z=q^k+b$, where $0\le b\le p_{k-1}$.
Then $\beta(z)=\max\{p_{k-2},b\}$, so $c=b$ is among the choices
in~\eqref{eq:choicesatinfinity}. For this choice, the induction
hypothesis in dimension $k$ gives, by~\eqref{eq:fullaffine},
\[
 A(z-b,d)+h_{d'}^{(\epsilon)}(b)
 =A(q^k,d)+h_{d'}^{(\epsilon)}(b)
 =h_d^{(\epsilon)}(z).
\]
It remains to show that the other choices of $c$ give at least this value.
If $b<c\le \beta(z)$, then $\beta(z)>b$, so $c\le \beta(z)=p_{k-2}$.
Thus $z-c>p_{k-1}-p_{k-2}=q^{k-1}$ and $z-c<z-b=q^k$.
Taking $a=z-c$ in~\eqref{eq:axisconfiguration} gives a set
$Z\subseteq\PP^k(\F_q)$ with $|Z|=z$. Hence
\[
 h_d^{(\epsilon)}(z)\le H_Z^{(\epsilon)}(d)
     =A(z-c,d)+h_{d'}^{(\epsilon)}(c).
\]

If $0\le c<b$, apply~\eqref{eq:globalinc} in
degree $d'$ with $j=k-1$, $v=c$ and $t=b-c$. By the induction
hypothesis in dimensions $k$ and $k-1$, respectively,
\[
 \mu_{C_{d'}^{(\epsilon)}(k)}(b)=h_{d'}^{(\epsilon)}(b),\qquad
 \mu_{C_{d'}^{(\epsilon)}(k-1)}(c)=h_{d'}^{(\epsilon)}(c).
\]
Thus~\eqref{eq:globalinc} gives
$h_{d'}^{(\epsilon)}(b)\le h_{d'}^{(\epsilon)}(c)+A(b-c,d')$. Since $d'\le d-1$,
\[
\begin{aligned}
 h_d^{(\epsilon)}(z)
 =A(q^k,d)+h_{d'}^{(\epsilon)}(b)
 \le A(q^k,d)+A(b-c,d-1)+h_{d'}^{(\epsilon)}(c)
 =A(z-c,d)+h_{d'}^{(\epsilon)}(c).
\end{aligned}
\]
For the last equality, the integers in $[q^k,z-c)$ are $q^k+i$ with
$0\le i<b-c<q^k$. If $i=(i_{k-1},\ldots,i_0)_q$, then
$q^k+i=(1,i_{k-1},\ldots,i_0)_q$, so its digit sum is
one more than that of $i$. This proves~\eqref{eq:choicesatinfinity}, and the
minimizing choice $c=b$ for $z\ge q^k$ satisfies $z-c=q^k$.

We now return to~\eqref{eq:target} for $2\le n\le p_{m-1}$.
The bound we use depends on whether $c=n_{m-2}$ is among the choices
in~\eqref{eq:choicesatinfinity} at $z=n$.

\smallskip
\noindent\textit{Case 2(a) ($n_{m-2}\le \beta(n)$).}
Taking $c=n_{m-2}$ in~\eqref{eq:choicesatinfinity} and
applying~\eqref{eq:induction-m-minus-two} gives
\[
 N_\Delta^{(\epsilon)}(d)
 \ge A(n-n_{m-2},d)+h_{d'}^{(\epsilon)}(n_{m-2})
 \ge h_d^{(\epsilon)}(n).
\]

\smallskip
\noindent\textit{Case 2(b) ($n_{m-2}>\beta(n)$).}
We use~\eqref{eq:induction-m-minus-one}. By~\eqref{eq:spacing} in
Lemma~\ref{lem:twoestimates}, we have $n_{m-1}\ge q\,n_{m-2}+1$.
Since $n_{m-2}>p_{k-2}$ and
$(q-1)p_{k-2}=q^{k-1}-1$, we have
\[
 n_{m-1}\ge q\,n_{m-2}+1>q^{k-1}+n_{m-2}>p_{k-1}.
\]
Since $n_{m-2}>\beta(n)\ge n-q^k$, we have 
\[
 0\le n-n_{m-1}<n-n_{m-2}-q^{k-1}<q^k-q^{k-1}.
\]
Choose $c$ attaining the minimum in~\eqref{eq:choicesatinfinity} at
$z=n_{m-1}$ with $q^{k-1}\le n_{m-1}-c\le q^k$, as shown above.
Then $h_d^{(\epsilon)}(n_{m-1})=A(n_{m-1}-c,d)+h_{d'}^{(\epsilon)}(c)$.
Applying~\eqref{eq:affineincrement} with $a=n_{m-1}-c$ and
$t=n-n_{m-1}$ gives
\[
 A(n-c,d)-A(n_{m-1}-c,d)\le A(n-n_{m-1},d-1).
\]
Note that $\beta(n_{m-1})\le \beta(n)$, and we may use the same $c$ at $z=n$.
By~\eqref{eq:choicesatinfinity}, the preceding bound and~\eqref{eq:induction-m-minus-one},
\[
\begin{aligned}
 h_d^{(\epsilon)}(n)
 \le A(n-c,d)+h_{d'}^{(\epsilon)}(c)
 \le h_d^{(\epsilon)}(n_{m-1})+A(n-n_{m-1},d-1)
 \le N_\Delta^{(\epsilon)}(d).
\end{aligned}
\]
This proves~\eqref{eq:target} for $n<q^m$.

\smallskip
\noindent\textit{Case 3 ($q^m\le n\le p_m$).} By Proposition~\ref{prop:reflection},
$\Delta^\perp$ is decreasing for the semigroup order. Its size is
$p_m-n\le p_{m-1}$. For this cardinality we have already proved
\eqref{eq:target} and the equality of the minima in dimension $m$.
Let $C=C_d^{(\epsilon)}(m)$ and $d^\perp=m(q-1)-d$, so that
$C^\perp=C_{d^\perp}^{(\epsilon^\perp)}(m)$ by~\eqref{eq:codedual}. Thus
\[
 N_{\Delta^\perp}^{(\epsilon^\perp)}(d^\perp)
 \ge h_{d^\perp}^{(\epsilon^\perp)}(p_m-n)=\mu_{C^\perp}(p_m-n).
\]
Adding $n-\dim C^\perp$ to this inequality and applying
\eqref{eq:footprintdual} on the left and~\eqref{eq:minrestrictiondual}
on the right gives
\[
\begin{aligned}
 N_\Delta^{(\epsilon)}(d)
 =n-\dim C^\perp+N_{\Delta^\perp}^{(\epsilon^\perp)}(d^\perp)
 \ge n-\dim C^\perp+\mu_{C^\perp}(p_m-n)
 =\mu_C(n)=h_d^{(\epsilon)}(n),
\end{aligned}
\]
where the last equality follows from the definition of $h_d^{(\epsilon)}(n)$,
since $p_{m-1}<q^m\le n\le p_m$.

In the least dimension containing $p_m-n$ rational points, choose
$W$ with $|W|=p_m-n$ attaining
$h_{d^\perp}^{(\epsilon^\perp)}(p_m-n)=\mu_{C^\perp}(p_m-n)$.
Since $p_m-n\le p_{m-1}$, we may embed $W$ in the hyperplane
$\mathcal H$ given by $X_0=0$. Applying~\eqref{eq:restrictiondual}
to $W^c$, which has $n$ points, gives
\[
 H_{W^c}^{(\epsilon)}(d)
 =n-\dim C^\perp+H_W^{(\epsilon^\perp)}(d^\perp)
 =\mu_C(n),
\]
where the last equality follows from the choice of $W$
and~\eqref{eq:minrestrictiondual}.
Write $\mathcal U=\PP^m\setminus\mathcal H$ and $b=n-q^m$. Since $W\subseteq\mathcal H(\F_q)$, we have
\[
 W^c=\mathcal U(\F_q)\sqcup T,\qquad
 T=\mathcal H(\F_q)\setminus W,\qquad |T|=n-q^m=b.
\]
Every set $\mathcal U(\F_q)\cup T$ with $T\subseteq\mathcal H(\F_q)$ and $|T|=b$
has $n$ points, and $W^c$ is one such set attaining $\mu_C(n)$.
For each such $T$, Lemma~\ref{lem:affinechartsets}\ref{part:fullaffinechart}
gives $H_{\mathcal U(\F_q)\cup T}^{(\epsilon)}(d)=A(q^m,d)+H_T^{(\epsilon)}(d')$.
Taking the minimum over $T$, we obtain
\[
\begin{aligned}
 h_d^{(\epsilon)}(n)
 &=\mu_C(n)=H_{W^c}^{(\epsilon)}(d)
 =\min_T H_{\mathcal U(\F_q)\cup T}^{(\epsilon)}(d)
 =A(q^m,d)+\min_T H_T^{(\epsilon)}(d')\\
 &=A(q^m,d)+\mu_{C_{d'}^{(\epsilon)}(m-1)}(b)
 =A(q^m,d)+h_{d'}^{(\epsilon)}(b).
\end{aligned}
\]
The last equality uses the induction hypothesis in dimension $m-1$.
This proves~\eqref{eq:fullaffine} and completes the proof.
\end{proof}

\subsection{Consequences for the generalized Hamming weights}

We are now ready to prove the first part of Theorem \ref{thm:main}.

\begin{proof}[Proof of \eqref{eq:sharpweights}]
Let $C=\PRM_q(d,m)$. For $0\le s\le p_m$, we have
\begin{equation}\label{eq:minimum-footprint}
 \mu_C(s)
   =\min\{\card{G\cap E_{m,d}}:G\subseteq E_m\text{ decreasing},
                                      \ \card G=s\},
\end{equation}
where $G$ is decreasing for the semigroup order $\preceq_m$.
Indeed, given such a set $G$, let
$\Delta=\{u\in D_m:\wdeg_m(u)\in G\}$.
By Lemma~\ref{lem:apery-footprint}\ref{part:apery-bijection}, $\wdeg_m$ maps $D_m$ bijectively onto $E_m$, so
$\wdeg_m(\Delta)=G$ and $|\Delta|=s$. Hence Theorem~\ref{thm:family} gives
\[
 |G\cap E_{m,d}|=N_\Delta^{(0)}(d)
 \ge h_d^{(0)}(s)=\mu_C(s).
\]
For equality, choose $Z$ with $|Z|=s$ attaining $\mu_C(s)$ and take
$G=\wdeg_m(\Delta_Z)$. By Lemma~\ref{lem:apery-footprint}\ref{part:apery-restriction}\nobreakdash--\ref{part:apery-decreasing}, this $G$
is decreasing for $\preceq_m$ and has $s$ elements. By
Proposition~\ref{prop:monomial-evaluations},
$|G\cap E_{m,d}|=H_Z(d)=\mu_C(s)$.

By~\eqref{eq:minimum-footprint}, $\mu_C(s)\le k_d(m)-r$ if and only if
some decreasing set $G\subseteq E_m$ with $\card G=s$ satisfies
$\card{G\cap E_{m,d}}\le k_d(m)-r$. Hence Remark~\ref{rem:weights-from-restrictions} gives
\[
\begin{aligned}
 d_r(C)
 &=p_m-\max\{s\in[0,p_m]:\mu_C(s)\le k_d(m)-r\}\\
 &=p_m-\max\{\card G:G\subseteq E_m\text{ decreasing},\
                         \card{G\cap E_{m,d}}\le k_d(m)-r\}.
\end{aligned}
\]
Since $\card{E_m}=p_m$ and $\card{E_{m,d}}=k_d(m)$, this gives
\[
 d_r(C)=\min\{\card{E_m\setminus G}:G\subseteq E_m\text{ decreasing},\
                                  \card{E_{m,d}\setminus G}\ge r\}.
\]
For each $G$ in this minimum, $E_{m,d}\setminus G$ contains at least
$r$ elements. Choose any $r$ of them to form $B$. If $f\in B$ and
$f\preceq_m g$ with $g\in E_m$, then $g\notin G$, because $g\in G$
would imply $f\in G$ as $G$ is decreasing. Thus $\nabla_{E_m}(B)\subseteq E_m\setminus G$.
Taking the minimum over all such $G$ gives
\[
 d_r(C)\ge
 \min_{\substack{B\subseteq E_{m,d}\\ \card B=r}}
 \card{\nabla_{E_m}(B)}.
\]
Conversely, given $B\subseteq E_{m,d}$ with $\card B=r$, let
$G=E_m\setminus\nabla_{E_m}(B)$. This $G$ is decreasing, and
$B\subseteq E_{m,d}\setminus G$ since every element of $B$ belongs to
its upward shadow. Thus \(G\) satisfies both conditions in the preceding minimum, so
\[
 d_r(C)\le \card{E_m\setminus G}=\card{\nabla_{E_m}(B)}.
\]
Taking the minimum over all \(B\subseteq E_{m,d}\) with \(\card B=r\)
gives the reverse inequality and proves~\eqref{eq:sharpweights}.
\end{proof}

\begin{remark}
The corresponding Feng--Rao bound~\cite{FR}, in the form
of~\cite[Eq.~(10)]{SJWei}, is sharp for the dual code as well.
For $1\le r\le p_m-k_d(m)$, we have
\[
 d_r\bigl(\PRM_q(d,m)^\perp\bigr)
   =\min_{\substack{B\subseteq E_m\setminus E_{m,d}\\ \card B=r}}
        \card{\{g\in E_m:g\preceq_m f\text{ for some }f\in B\}}.
\]
The set counted on the right is the downward shadow of $B$.
By~\eqref{eq:shortendual}, the subcode of the dual supported on $Z$ has
dimension $\card Z-H_Z(d)$. Thus, by
\eqref{eq:minimum-footprint}, the $r$-th weight of the dual is the
smallest size of a set $G\subseteq E_m$ decreasing for $\preceq_m$
with $\card{G\setminus E_{m,d}}\ge r$. Any such $G$ contains the downward
shadow of $r$ elements of $E_m\setminus E_{m,d}$, and every such
shadow is itself a decreasing set with this property.
The reflection of Proposition~\ref{prop:reflection} interchanges
the two shadows, as in~\cite[Prop.~3.10]{SJWei}.
\end{remark}

The construction in~\cite[Lem.~6.10]{SJ} gives an upper bound for the
weights by realizing a subcode supported on a projective subspace.
Applying Theorem~\ref{thm:family} to the dual codes gives equality in
this bound, as asked in~\cite[Rem.~6.11]{SJ}.

\begin{corollary}\label{cor:lift}
Let $d\ge1$, $0\le t\le m-1$, and $\ell=m-t$. For every
$1\le r\le k_d(\ell)$,
\[
 d_r\bigl(\PRM_q(d+t(q-1),m)\bigr)=d_r\bigl(\PRM_q(d,\ell)\bigr).
\]
\end{corollary}

\begin{proof}
The two codes in the statement have the same complementary degree
$\delta=\ell(q-1)-d=m(q-1)-(d+t(q-1))$. By \eqref{eq:codedual} their duals are
$C_\delta^{(\epsilon)}(m)$ and $C_\delta^{(\epsilon)}(\ell)$ with the same
$\epsilon$, since $d+t(q-1)\equiv d\bmod{q-1}$. Here $\epsilon=1$ if $q-1\mid d$, and $\epsilon=0$ otherwise. For $0\le s\le p_\ell$,
Theorem~\ref{thm:family} gives
\[
 \mu_{C_\delta^{(\epsilon)}(m)}(s)=h_\delta^{(\epsilon)}(s)
 =\mu_{C_\delta^{(\epsilon)}(\ell)}(s).
\]
By \eqref{eq:shortendual}, the largest
dimension of a subcode supported on $s$ coordinates is therefore
$s-h_\delta^{(\epsilon)}(s)$ for both original codes.
For $1\le r\le k_d(\ell)$ this dimension reaches $r$ or more by $s=p_\ell$.
The least $s$ for which it does so gives the two generalized Hamming
weights in the statement.
\end{proof}

Theorem~\ref{thm:family} also gives a recursion for the generalized
Hamming weights themselves. The affine weights occurring in the
recursion are given by Heijnen and Pellikaan~\cite[Thm.~5.10]{HP}.

\begin{corollary}\label{cor:affine-weight-recursion}
Let \(m\ge2\), \(d\ge1\), and \(d'=d-q+1\). Write
\[
 r_1=k_{d'}^{(0)}(m-1),\qquad r_2=k_d(m)-k_d(m-1),\qquad
 \mathcal T=C_{d'}^{(0)}(m-2).
\]
Here \(r_2=\dim\RM_q(d-1,m)\) by~\cite[Cor.~1]{SanJose}.
For \(1\le r\le k_d(m)\), we have
\begin{equation}\label{eq:affine-weight-recursion}
 d_r(\PRM_q(d,m))=
 \begin{cases}
 d_r\bigl(C_{d'}^{(0)}(m-1)\bigr), & 1\le r\le r_1,\\[2pt]
 q^{m-1}+d_{r-r_1+\dim \mathcal T}\bigl(\RM_q(d,m)\oplus \mathcal T\bigr),
    & r_1<r\le r_2,\\[2pt]
 q^m+d_{r-r_2}\bigl(\PRM_q(d,m-1)\bigr), & r_2<r\le k_d(m).
 \end{cases}
\end{equation}
\end{corollary}

\begin{proof}
Write \(C=\PRM_q(d,m)\).
By Theorem~\ref{thm:family}, \(\mu_C(n)=\mu_{\PRM_q(d,m-1)}(n)\)
for \(0\le n\le p_{m-1}\). At \(n=p_{m-1}\) the restriction in
\(\PP^{m-1}(\F_q)\) is to the full set of points, so
\(\mu_C(p_{m-1})=k_d(m-1)=k_d(m)-r_2\).
Taking \(b=0\) in~\eqref{eq:fullaffine} gives \(\mu_C(q^m)=A(q^m,d)\).
Taking \(b=p_{m-1}\) gives
\[
 k_d(m)=\mu_C(p_m)=A(q^m,d)+h_{d'}^{(0)}(p_{m-1})=A(q^m,d)+r_1,
\]
since \(q^m+p_{m-1}=p_m\) and \(h_{d'}^{(0)}(p_{m-1})=k_{d'}^{(0)}(m-1)=r_1\).
As \(p_{m-1}<q^m\) and \(\mu_C\) is nondecreasing, we obtain
\[
 k_d(m)-r_2=\mu_C(p_{m-1})\le\mu_C(q^m)=k_d(m)-r_1,
\]
and hence \(r_1\le r_2\).

The first case follows from Corollary~\ref{cor:lift} in degree \(d'\) with \(t=1\)
when \(d'>0\). For \(d'\le0\) we have \(r_1=0\). If \(r_2<r\le k_d(m)\), then for every \(p_{m-1}\le n\le p_m\) we have
\(\mu_C(n)\ge\mu_C(p_{m-1})=k_d(m)-r_2>k_d(m)-r\).
Thus only \(n<p_{m-1}\) can occur in the maximum in~\eqref{eq:max-zeros-weight}.
On this range \(\mu_C(n)=\mu_{\PRM_q(d,m-1)}(n)\), and
\(k_d(m)-r=k_d(m-1)-(r-r_2)\). Hence
\[
\begin{aligned}
 p_m-d_r(C)
 &=\max\{0\le n<p_{m-1}:\mu_C(n)\le k_d(m)-r\}\\
 &=\max\{0\le n\le p_{m-1}:
       \mu_{\PRM_q(d,m-1)}(n)\le k_d(m-1)-(r-r_2)\}\\
 &=p_{m-1}-d_{r-r_2}(\PRM_q(d,m-1)).
\end{aligned}
\]
In the second maximum we may include \(n=p_{m-1}\), since
\(\mu_{\PRM_q(d,m-1)}(p_{m-1})=k_d(m-1)>k_d(m-1)-(r-r_2)\).
The last equality is~\eqref{eq:max-zeros-weight} for \(\PRM_q(d,m-1)\).
Since \(p_m-p_{m-1}=q^m\), this proves the last case.

Suppose \(r_1<r\le r_2\), and write \(C'=\RM_q(d,m)\oplus \mathcal T\).
We claim that \(\mu_{C'}(n)=\mu_C(n)\) for \(p_{m-1}\le n\le q^m\).
For fixed \(b\in[0,p_{m-2}]\), we may choose the \(n-b\) coordinates of the affine
code and the \(b\) coordinates of \(\mathcal T\) independently. Since the
restriction of \(C'\) is the direct sum of the two restrictions,
the least possible dimension is
\(\mu_{\RM_q(d,m)}(n-b)+\mu_{\mathcal T}(b)=A(n-b,d)+\mu_{\mathcal T}(b)\)
by Lemma~\ref{lem:affinehilbert}. Minimizing over \(b\) gives
\[
 \mu_{C'}(n)=\min_{0\le b\le p_{m-2}}\{A(n-b,d)+\mu_{\mathcal T}(b)\}.
\]
By Theorem~\ref{thm:family}, we have \(\mu_{\mathcal T}(b)=h_{d'}^{(0)}(b)\) for
\(0\le b\le p_{m-2}\) and \(\mu_C(n)=h_d^{(0)}(n)\).
For \(p_{m-1}<n<q^m\), equation~\eqref{eq:varypoints} therefore gives
\(\mu_{C'}(n)=\mu_C(n)\).
At either endpoint, \(q^{m-1}\le n-b\le q^m\) for every \(0\le b\le p_{m-2}\).
Thus, for each such \(b\), we may choose \(Z\) with \(\card Z=n\) such that
\[
 \dim(C|_Z)=A(n-b,d)+\mu_{\mathcal T}(b)
\]
by~\eqref{eq:axisconfiguration}. Since \(\mu_C(n)\) is the minimum
over all such \(Z\), taking the minimum over \(b\) gives
\(\mu_C(n)\le\mu_{C'}(n)\).
When \(n=p_{m-1}\), taking \(b=p_{m-2}\) gives an affine hyperplane
together with all its points at infinity. For this set \(Z\),
Section~\ref{ss:duality} gives \(H_Z(d)=k_d(m-1)\), so
\[
 \mu_{C'}(p_{m-1})\le A(q^{m-1},d)+\mu_{\mathcal T}(p_{m-2})
   =k_d(m-1)=\mu_C(p_{m-1}).
\]
When \(n=q^m\), taking \(b=0\) gives the full affine chart, so
\[
 \mu_{C'}(q^m)\le A(q^m,d)+\mu_{\mathcal T}(0)=A(q^m,d)=\mu_C(q^m).
\]
This proves the claim at both endpoints.

Since \(r_1<r\le r_2\), we have \(k_d(m)-r_2\le k_d(m)-r<k_d(m)-r_1\).
Substituting \(\mu_C(p_{m-1})=k_d(m)-r_2\) and \(\mu_C(q^m)=k_d(m)-r_1\) gives
\[
 \mu_C(p_{m-1})\le k_d(m)-r<\mu_C(q^m).
\]
Since \(\mu_{C'}\) and
\(\mu_C\) agree on this interval and are nondecreasing, the largest
\(n\) for which their value is at most \(k_d(m)-r\) is the same for both
codes. The dimension of \(C'\) is \(A(q^m,d)+\dim \mathcal T=k_d(m)-r_1+\dim \mathcal T\).
Thus the index \(s\) for which \(\dim C'-s=k_d(m)-r\) is \(s=r-r_1+\dim \mathcal T\).
Applying~\eqref{eq:max-zeros-weight} to both codes gives
\[
 p_m-d_r(C)=q^m+p_{m-2}-d_s(C').
\]
The difference between the two lengths is \(q^{m-1}\), as required.
\end{proof}

To compute the middle case of~\eqref{eq:affine-weight-recursion}, we
use \(d_0(D)=0\) for any linear code \(D\). For
\(0\le s\le\dim\RM_q(d,m)+\dim \mathcal T\), we have
\[
 d_s\bigl(\RM_q(d,m)\oplus \mathcal T\bigr)
   =\min_{\substack{i+j=s\\0\le i\le\dim\RM_q(d,m)\\0\le j\le\dim \mathcal T}}
     \{d_i(\RM_q(d,m))+d_j(\mathcal T)\}.
\]
Indeed, the support of a subcode is the disjoint union of the supports
of its two projections, as in~\cite{SJMPC}. If an
\(s\)-dimensional subcode projects onto an \(i\)-dimensional subcode
of \(\RM_q(d,m)\), the kernel of this projection gives an
\((s-i)\)-dimensional subcode of \(\mathcal T\). Its support therefore has
size at least \(d_i(\RM_q(d,m))+d_{s-i}(\mathcal T)\). The reverse inequality
follows by taking direct sums of subcodes attaining the two weights.
The recursion stops in dimension zero or one. On \(\PP^1\),
\(d_r(\PRM_q(d,1))=q+1-k_d(1)+r\) for \(d\ge1\) and
\(1\le r\le k_d(1)\), since a set of \(n\) points imposes
\(\min(n,d+1)\) independent conditions for \(0\le n\le q+1\).
Equivalently, these codes are maximum distance separable (MDS).

\begin{remark}
Let \(Z\subseteq\PP^m(\F_q)\) have \(a\) points in the affine chart and
\(c\) points at infinity, and write \(d'=d-q+1\). Restricting first to
either part of \(Z\) gives
\[
 H_Z(d)\ge
 \max\{A(a,d)+h_{d'}^{(0)}(c),\ A(a,d-1)+h_d^{(0)}(c)\}.
\]
By Remark~\ref{rem:weights-from-restrictions}, a short computation shows
that minimizing the right-hand side over all splits \(a+c=n\) and
substituting the result in~\eqref{eq:max-zeros-weight} recovers the lower
bound of~\cite[Thm.~7]{SanJose}.
For \(p_{m-1}<n<q^m\), Theorem~\ref{thm:family} shows that the
minimum over \(c\le p_{m-2}\) equals \(h_d^{(0)}(n)\), since
Lemma~\ref{lem:affinechartsets}\textup{(i)} realizes the first
term for every such split. Similarly, the split with \(a=0\) suffices
for \(n\le p_{m-1}\), and the one with \(a=q^m\) for \(n\ge q^m\), by
Theorem~\ref{thm:family} and Lemma~\ref{lem:affinechartsets}\textup{(ii)}.
Hence the bound of~\cite[Thm.~7]{SanJose} is sharp unless one of the
remaining splits allows more common zeros.

For example, take \(q=4\), \(d=3\), and \(m=r=2\). The split
\((a,c)=(8,3)\) gives estimates \(7\) and \(8\), both at most
\(k_3(2)-2=8\). Thus the estimates allow \(11\) common zeros, which gives
the bound \(10\) of~\cite[Ex.~3]{SanJose}. Here \(p_1<11<q^2\) and
\(c=3>p_0=1\), and Corollary~\ref{cor:affine-weight-recursion}
gives \(d_2(\PRM_4(3,2))=4+d_2(\RM_4(3,2))=11\), so the true
maximum is \(10\) common zeros.
\end{remark}

\section{The Hilbert functions of the two point sets}\label{sec:identification}

It remains to prove that the minimum in Theorem~\ref{thm:family} is
attained by one of the two point sets of~\cite[Sec.~6]{SJ}.
We recall their construction and determine which choices for the number
of points at infinity in~\eqref{eq:varypoints} attain the minimum.

\subsection{The two projective point sets}\label{ss:two-point-sets}
For \(n=0\) let \(Z_0^-=Z_0^+=\emptyset\). For \(n>0\) write
\(n=aq^s+b\), where \(1\le a\le q-1\) and \(0\le b<q^s\).
As in~\cite[Sec.~6]{SJ}, fix an ordering of \(\F_q\) and use it in
every affine coordinate.
\begin{enumerate}[label=\textup{(\roman*)}]
\item If \(b\le p_{s-1}\), take \(\mathcal L_m(aq^s)\) in the
chart \(X_0\ne0\) of \(\PP^m\). This is a union of \(a\) parallel affine
\(s\)-spaces. In their common projective subspace of dimension \(s-1\)
at infinity, choose \(Z_b^-\) and \(Z_b^+\) recursively. Taking the union of the affine
points with \(Z_b^-\) or \(Z_b^+\) gives \(Z_n^-\) or \(Z_n^+\), respectively.

\item If \(b>p_{s-1}\), then \(p_s<n<q^{s+1}\) and \(s<m\).
Take a projective subspace of dimension \(s+1\) with
hyperplane at infinity \(\mathcal H\). In this space, let
\[
 Z_n^-=\mathcal L_{s+1}(n),\qquad
 Z_n^+=\mathcal H(\F_q)\cup\mathcal L_{s+1}(n-p_s).
\]
\end{enumerate}
For \(d\ge1\) and \(1\le r\le k_d(m)\), the upper bound
of~\cite[Thm.~6.7]{SJ} on the \(r\)-th generalized Hamming weight is
\begin{equation}\label{eq:mainweights}
 \mathcal B_r(q,d,m)
   =p_m-\max\bigl\{n\in[0,p_m]:
      \min\{H_{Z_n^-}(d),H_{Z_n^+}(d)\}\le k_d(m)-r\bigr\}.
\end{equation}

\subsection{The number of points at infinity}
Let $k\ge2$ and $p_{k-1}<n<q^k$. For $d\ge1$ and an allowed choice
of $\epsilon$, write
\begin{equation}\label{eq:fixedcvalue}
 J_{d,n}^{(\epsilon)}(c)
    = A(n-c,d)+h_{d-q+1}^{(\epsilon)}(c),
\end{equation}
for $0\le c\le p_{k-2}$.
By~\eqref{eq:varypoints}, the minimum of these values is
$h_d^{(\epsilon)}(n)$.

\begin{lemma}\label{lem:minimizingchoices}
Let $k\ge2$ and suppose $p_{k-1}<n<q^k$. Write $n=aq^{k-1}+b$, with $1\le a\le q-1$ and
$0\le b<q^{k-1}$. For $d\ge1$ and either allowed choice of $\epsilon$,
the minimum of $J_{d,n}^{(\epsilon)}(c)$ over $0\le c\le p_{k-2}$ is
attained at $c=b$ if $b\le p_{k-2}$, and at $c=0$ or $c=p_{k-2}$
if $b>p_{k-2}$.
\end{lemma}

\begin{proof}
For $d\ge k(q-1)$ we have $A(n-c,d)=n-c$. Since $c\leq p_{k-2}$,
Theorem~\ref{thm:family} allows us to compute $h_{d-q+1}^{(\epsilon)}(c)$
in $\PP^{k-2}$. We have $d-q+1>(k-2)(q-1)$, and thus
$C_{d-q+1}^{(\epsilon)}(k-2)$ is the full space, which gives $h_{d-q+1}^{(\epsilon)}(c)=c$ and $J_{d,n}^{(\epsilon)}(c)=n$ for every $0\le c\le p_{k-2}$.
Take $0<d<k(q-1)$, write $d'=d-q+1$ and let $d^\perp=k(q-1)-d$.
For $q^{k-1}\le t<q^k$, write $t=(t_{k-1},\ldots,t_0)_q$ and let
$t^*=(q^k-1-t)+q^{k-1}$. Since $q^k-1-t=(q-1-t_{k-1},\ldots,q-1-t_0)_q$ and
$t_{k-1}\ge1$, adding $q^{k-1}$ gives no carry. Hence
\[
 t^*=\bigl(q-t_{k-1},\,q-1-t_{k-2},\,\ldots,\,q-1-t_0\bigr)_q.
\]
Thus $\sigma_q(t)+\sigma_q(t^*)=k(q-1)+1=d+d^\perp+1$.
By the definition of $A$, the difference $A(t+1,d)-A(t,d)$ is one
if $\sigma_q(t)\le d$ and zero otherwise. The same holds for $t^*$
and $d^\perp$. Since exactly one of $\sigma_q(t)\le d$ and
$\sigma_q(t^*)\le d^\perp$ holds, we obtain
\[
 \bigl(A(t+1,d)-A(t,d)\bigr)
 +\bigl(A(t^*+1,d^\perp)-A(t^*,d^\perp)\bigr)=1.
\]
Since $t^*+1=q^k+q^{k-1}-t$, this identity shows that
$A(t,d)-A(q^k+q^{k-1}-t,d^\perp)-t$ is constant on
$[q^{k-1},q^k]$.

Let $C=C_{d'}^{(\epsilon)}(k-2)$. Since $d'=d-q+1$, its complementary
degree is $(k-2)(q-1)-d'=(k-1)(q-1)-d=d^\perp-q+1$.
Thus $C^\perp=C_{d^\perp-q+1}^{(\epsilon^\perp)}(k-2)$
by~\eqref{eq:codedual}. For $0\le c\le p_{k-2}$,
Theorem~\ref{thm:family} in dimension $k-2$ gives
\[
 \mu_C(c)=h_{d'}^{(\epsilon)}(c),\qquad
 \mu_{C^\perp}(p_{k-2}-c)
 =h_{d^\perp-q+1}^{(\epsilon^\perp)}(p_{k-2}-c).
\]
Since $C$ has length $p_{k-2}$, substituting these values
in~\eqref{eq:minrestrictiondual} at cardinality $c$ gives
\[
 h_{d'}^{(\epsilon)}(c)-h_{d^\perp-q+1}^{(\epsilon^\perp)}(p_{k-2}-c)-c
 =-\dim C^\perp=-k_{d^\perp-q+1}^{(\epsilon^\perp)}(k-2),
\]
which is independent of $c$.

For $0\le c\le p_{k-2}$, write $t=n-c$ and $c'=p_{k-2}-c$.
Then $q^{k-1}<t<q^k$ and $(p_k-n)-c'=q^k+q^{k-1}-t$.
Since $t+c=n$, expanding~\eqref{eq:fixedcvalue} gives
\[
\begin{aligned}
 J_{d,n}^{(\epsilon)}(c)-J_{d^\perp,p_k-n}^{(\epsilon^\perp)}(c')
 =n+\bigl[A(t,d)-A(q^k+q^{k-1}-t,d^\perp)-t\bigr]
+\bigl[h_{d'}^{(\epsilon)}(c)
       -h_{d^\perp-q+1}^{(\epsilon^\perp)}(c')-c\bigr].
\end{aligned}
\]
The digit calculation shows that the first bracket is constant in $t$,
and duality in $\PP^{k-2}$ shows that the second is constant in $c$.
Choose $c_0\in[0,p_{k-2}]$ minimizing $J_{d,n}^{(\epsilon)}(c)$
on this interval. For any $0\le c'\le p_{k-2}$, the preceding difference
has the same value at $c=p_{k-2}-c'$ and at $c=c_0$. Rearranging gives
\[
 J_{d^\perp,p_k-n}^{(\epsilon^\perp)}(c')
 -J_{d^\perp,p_k-n}^{(\epsilon^\perp)}(p_{k-2}-c_0)
 =J_{d,n}^{(\epsilon)}(p_{k-2}-c')-J_{d,n}^{(\epsilon)}(c_0)\ge0,
\]
where the inequality follows from the choice of $c_0$. Thus the dual
minimum is attained at $p_{k-2}-c_0$. For every $0\le c\le p_{k-2}$,
we therefore have
\begin{equation}\label{eq:fixedcdual}
\begin{aligned}
 J_{d,n}^{(\epsilon)}(c)-J_{d^\perp,p_k-n}^{(\epsilon^\perp)}(p_{k-2}-c)
 =h_d^{(\epsilon)}(n)-h_{d^\perp}^{(\epsilon^\perp)}(p_k-n)
 =n-k_{d^\perp}^{(\epsilon^\perp)}(k).
\end{aligned}
\end{equation}
The first equality follows by evaluating the constant difference at $c=c_0$
and using~\eqref{eq:varypoints}. The second follows from~\eqref{eq:minrestrictiondual}
applied to $C_d^{(\epsilon)}(k)$.

Suppose first that $b\le p_{k-2}$. Since $n>p_{k-1}$, we have $a\ge2$ and
$p_k-n=(q+1-a)q^{k-1}+(p_{k-2}-b)$. Subtracting~\eqref{eq:fixedcdual} at $b$ from the same identity at $c$ gives
\[
 J_{d,n}^{(\epsilon)}(c)-J_{d,n}^{(\epsilon)}(b)
 =J_{d^\perp,p_k-n}^{(\epsilon^\perp)}(p_{k-2}-c)
  -J_{d^\perp,p_k-n}^{(\epsilon^\perp)}(p_{k-2}-b).
\]
It suffices to prove that the left-hand side is nonnegative for $0\le c\le b$.
Indeed, if $b<c\le p_{k-2}$, then $0\le p_{k-2}-c<p_{k-2}-b$,
so the same inequality in degree $d^\perp$ with cardinality $p_k-n$
and remainder $p_{k-2}-b$ makes the right-hand side nonnegative.

For $0\le c\le b$, subtracting $aq^{k-1}$
from each integer in $[aq^{k-1},n-c)$ lowers its digit sum by $a$, since
$\sigma_q(aq^{k-1}+i)=a+\sigma_q(i)$ for $0\le i<b-c<q^{k-1}$.
Since $a\le q-1$, we have $d-a\ge d'$. By Theorem~\ref{thm:family},
\[
 \mu_{C_{d'}^{(\epsilon)}(k-1)}(b)=h_{d'}^{(\epsilon)}(b),\qquad
 \mu_{C_{d'}^{(\epsilon)}(k-2)}(c)=h_{d'}^{(\epsilon)}(c).
\]
Using these equalities in~\eqref{eq:globalinc} in degree $d'$ with
$j=k-2$, $v=c$ and $t=b-c$, we obtain
\[
 A(n-c,d)-A(aq^{k-1},d)=A(b-c,d-a)
 \ge A(b-c,d')
 \ge h_{d'}^{(\epsilon)}(b)-h_{d'}^{(\epsilon)}(c).
\]
Thus $J_{d,n}^{(\epsilon)}(c)\ge J_{d,n}^{(\epsilon)}(b)$.

Now let $b>p_{k-2}$ and fix $0\le c\le p_{k-2}$. We compare
$J_{d,n}^{(\epsilon)}(c)$ with its value at $0$ in the first case
and with its value at $p_{k-2}$ in the second.

\smallskip
\noindent\textit{Case 1 ($b-c\ge(q-a)q^{k-2}$).} We use
\[
 h_{d'}^{(\epsilon)}(c)\ge A(c,d'-1).
\]
For $d'\le0$ the right side is zero. For $d'>0$, let $Z$ be any set of projective points with $|Z|=c$.
Partition $Z$ into the parts $Z_i$ formed by the points whose first
nonzero coordinate is in position $i$. On $Z_i$, homogenize
affine polynomials of degree at most $d'-1$ with $X_i$ and multiply by
$X_i$ to obtain forms of degree $d'$ vanishing on all later parts.
Counting conditions from the last part to the first gives at least
$\sum_i A(|Z_i|,d'-1)\ge A(c,d'-1)$, by Lemma~\ref{lem:affinehilbert}
and~\eqref{eq:affineinterval}.

The leading digit of every integer in $[b-c,b)$,
written with $k-1$ digits, is at least $q-a$. Subtracting
$(q-a)q^{k-2}$ lowers each digit sum by $q-a$.
The translated interval has length $c$, so
\eqref{eq:affineinterval} and the preceding lower bound give
\[
 A(n,d)-A(n-c,d)=A(b,d-a)-A(b-c,d-a)
      \le A(c,d-q)\le h_{d'}^{(\epsilon)}(c).
\]
Thus $J_{d,n}^{(\epsilon)}(c)\ge J_{d,n}^{(\epsilon)}(0)$.

\smallskip
\noindent\textit{Case 2 ($b-c<(q-a)q^{k-2}$).}
Since $p_{k-2}<b<q^{k-1}$, we have
$p_{k-2}<p_{k-1}-b<q^{k-1}$. Thus
$p_k-n=(q-a)q^{k-1}+(p_{k-1}-b)$ has leading digit $q-a$
and remainder $p_{k-1}-b$. Moreover,
\[
 (p_{k-1}-b)-(p_{k-2}-c)
 =q^{k-1}-(b-c)>q^{k-1}-(q-a)q^{k-2}=aq^{k-2}.
\]
Since $a=q-(q-a)$, Case~1 applies in degree $d^\perp$ at cardinality
$p_k-n$ with $p_{k-2}-c$ in place of $c$. Subtracting~\eqref{eq:fixedcdual}
at $p_{k-2}$ from the same identity at $c$ therefore gives
\[
 J_{d,n}^{(\epsilon)}(c)-J_{d,n}^{(\epsilon)}(p_{k-2})
 =J_{d^\perp,p_k-n}^{(\epsilon^\perp)}(p_{k-2}-c)
  -J_{d^\perp,p_k-n}^{(\epsilon^\perp)}(0)\ge0.
\]
Thus, \(J_{d,n}^{(\epsilon)}(c)\ge J_{d,n}^{(\epsilon)}(p_{k-2})\).

Taking both cases into consideration, the minimum is attained at $0$ or $p_{k-2}$.
\end{proof}

Finally, we can prove the second part of Theorem \ref{thm:main}.

\begin{proof}[Proof of \eqref{eq:mainHilbert}]
We prove by induction on $n$, in all degrees and for both choices of
$\epsilon$ whenever allowed, that
\[
 h_d^{(\epsilon)}(n)
    =\min\{H_{Z_n^-}^{(\epsilon)}(d),H_{Z_n^+}^{(\epsilon)}(d)\}.
\]
Let \(d\ge1\). For \(1\le n<q\), the two sets coincide and consist
of \(n\) affine points in a copy of \(\PP^1\).
The proof of Theorem~\ref{thm:family} shows that
\(H_Z^{(\epsilon)}(d)=h_d^{(\epsilon)}(n)\) for every
\(Z\subseteq\PP^1(\F_q)\) with \(\card Z=n\).

For $n\ge q$, write $n=aq^s+b$ as in the construction. Suppose first
that $b\le p_{s-1}$. When $a=1$, equation~\eqref{eq:fullaffine} in dimension $s$
gives $h_d^{(\epsilon)}(n)=A(q^s,d)+h_{d-q+1}^{(\epsilon)}(b)$.
When $a\ge2$, we have $p_s<n<q^{s+1}$, so~\eqref{eq:varypoints}
applies in dimension $s+1$. Since $b\le p_{s-1}$,
Lemma~\ref{lem:minimizingchoices} shows that the minimum is attained
at $c=b$. Hence
\[
 h_d^{(\epsilon)}(n)
 =\min_{0\le c\le p_{s-1}}J_{d,n}^{(\epsilon)}(c)
 =J_{d,n}^{(\epsilon)}(b)
 =A(aq^s,d)+h_{d-q+1}^{(\epsilon)}(b).
\]
By Lemmas~\ref{lem:affinehilbert} and~\ref{lem:familyrestriction}, we have
\(H_{Z_n^\pm}^{(\epsilon)}(d)
 =A(aq^s,d)+H_{Z_b^\pm}^{(\epsilon)}(d-q+1)\).
Since $b<n$, the induction hypothesis gives the desired minimum.

Now suppose $b>p_{s-1}$ and let $k=s+1$. Here $n<q^k$, so for
$d\ge k(q-1)$ every $Z\subseteq\PP^k(\F_q)$ with $|Z|=n$ imposes $n$ independent
conditions. For $d=k(q-1)$ this follows from~\eqref{eq:topdegree}, and for
$d>k(q-1)$ the code $C_d^{(\epsilon)}(k)$ is the full space
$\F_q^{p_k}$ by Section~\ref{ss:duality}. 
For $0<d<k(q-1)$, let $d^\perp=k(q-1)-d$ and take
$\epsilon^\perp$ as in Section~\ref{ss:duality}.
Lemma~\ref{lem:minimizingchoices} gives the smaller of
$J_{d,n}^{(\epsilon)}(0)$ and $J_{d,n}^{(\epsilon)}(p_{k-2})$.
By Lemma~\ref{lem:affinehilbert}, the affine set $Z_n^-$ gives
$H_{Z_n^-}^{(\epsilon)}(d)=A(n,d)=J_{d,n}^{(\epsilon)}(0)$.
The complement of $Z_n^+$ in $\PP^k(\F_q)$ consists of the last
$p_k-n$ points in the affine chart. Reversing the coordinate
orderings makes these the first $p_k-n$ points.
Lemma~\ref{lem:affinehilbert} then gives
\[
 H_{(Z_n^+)^c}^{(\epsilon^\perp)}(d^\perp)
 =A(p_k-n,d^\perp)
 =J_{d^\perp,p_k-n}^{(\epsilon^\perp)}(0),
\]
where the last equality follows from~\eqref{eq:fixedcvalue} at $c=0$.
Applying~\eqref{eq:restrictiondual} to $Z_n^+$ gives
\[
\begin{aligned}
 H_{Z_n^+}^{(\epsilon)}(d)
 =n-k_{d^\perp}^{(\epsilon^\perp)}(k)
      +H_{(Z_n^+)^c}^{(\epsilon^\perp)}(d^\perp)
 =n-k_{d^\perp}^{(\epsilon^\perp)}(k)
      +J_{d^\perp,p_k-n}^{(\epsilon^\perp)}(0)
 =J_{d,n}^{(\epsilon)}(p_{k-2}),
\end{aligned}
\]
where the last equality is~\eqref{eq:fixedcdual} with $c=p_{k-2}$.

This completes the induction for every integer $d$ and every
allowed choice of $\epsilon$. By Theorem~\ref{thm:family},
$h_d^{(\epsilon)}(n)$ is the minimum of $H_Z^{(\epsilon)}(d)$
over all $Z\subseteq\PP^m(\F_q)$ with $|Z|=n$ whenever $n\le p_m$.
For $d\ge1$ we have $H_Z^{(0)}(d)=H_Z(d)$, so the case
$\epsilon=0$ gives~\eqref{eq:mainHilbert}.
\end{proof}

Write \(h_d(n)=h_d^{(0)}(n)\) as before. For \(d,n\ge1\), write \(n=aq^s+b\)
as in Section~\ref{ss:two-point-sets}. By~\eqref{eq:mainHilbert} and the
recursion for the two point sets in~\cite[Prop.~6.6]{SJ}, we have
\begin{equation}\label{eq:canonical}
 h_d(n)=
 \begin{cases}
 A(aq^s,d)+h_{d-q+1}(b),& b\le p_{s-1},\\[2pt]
 \min\{A(n,d),\,k_d(s)+A(n-p_s,d-1)\},& b>p_{s-1}.
 \end{cases}
\end{equation}
Here \(h_d(0)=0\), and \(h_d(n)=0\) for \(d\le0\) by the conventions
of Section~\ref{ss:duality}.
The dimensions occurring in \eqref{eq:canonical} may themselves be
computed as \(k_d(s)=\sum_{j=0}^s A(q^j,d-1)\) for \(d\ge1\)
\cite[Cor.~1]{SanJose}.

The generalized Hamming weights can be read off from the jumps of \(h_d\).

\begin{corollary}\label{cor:weights}
Let \(d\ge1\), and let \(j_1<\cdots<j_{k_d(m)}\) be the integers
\(0\le n<p_m\) for which \(h_d(n+1)=h_d(n)+1\). Then
\[
 d_r(\PRM_q(d,m))=p_m-j_{k_d(m)-r+1},
\]
for \(1\le r\le k_d(m)\).
\end{corollary}

\begin{proof}
By Theorem~\ref{thm:family}, \(h_d(n)=\mu_{\PRM_q(d,m)}(n)\).
Thus Remark~\ref{rem:weights-from-restrictions} shows that \(h_d(n)\)
counts the generalized Hamming weights greater than \(p_m-n\).
Therefore, it increases from \(n\) to \(n+1\) precisely when \(p_m-n\)
is a generalized Hamming weight. Since the weights are strictly
increasing, these values of \(n\) occur in reverse order of \(r\).
Since \(h_d(0)=0\) and each increase is by one,
\[
 j_{k_d(m)-r+1}=\max\{n\in[0,p_m]:h_d(n)\le k_d(m)-r\}.
\]
By~\eqref{eq:max-zeros-weight}, this maximum is \(p_m-d_r(\PRM_q(d,m))\).
Comparing with~\eqref{eq:mainweights} gives
\(d_r(\PRM_q(d,m))=\mathcal B_r(q,d,m)\), as conjectured
in~\cite[Conj.~6.9]{SJ}.
\end{proof}

\section*{Declaration of AI}
ChatGPT produced an initial proof of the conjectured formula for the
generalized Hamming weights of projective Reed--Muller codes. It
treated the conjecture in the form stated in the author's previous
paper~\cite[Conj.~6.9]{SJ} through a detailed combinatorial analysis
of sets of exponent vectors. The author subsequently developed
alternative arguments for most steps, reformulated the proof in
terms of a numerical semigroup and sets of exponents decreasing for
its order, and connected parts of the proof with known bounds such as the Andersen--Geil and Feng--Rao bounds. All content, claims, and conclusions have been reviewed and remain the responsibility of the author.

\end{document}